\documentclass[12pt]{article}

\usepackage{amssymb,amsmath,amsfonts,eurosym,geometry,ulem,graphicx,caption,color, xcolor, setspace,comment,footmisc,caption,pdflscape,subfigure,array, booktabs, enumitem, hyperref}
\hypersetup{hidelinks}
\usepackage[round]{natbib}
\usepackage{xurl}
\usepackage{soul}
\usepackage{titlesec}
\usepackage{needspace,placeins}

\newtheorem{proposition}{Proposition}

\newtheorem{lemma}{Lemma}

\newtheorem{theorem}{Theorem}
\newtheorem{corollary}{Corollary}
\newenvironment{proof}[1][Proof]{\noindent\textbf{#1.} }{\ \rule{0.5em}{0.5em}}

\newcolumntype{L}[1]{>{\raggedright\let\newline\\arraybackslash\hspace{0pt}}m{#1}}
\newcolumntype{C}[1]{>{\centering\let\newline\\arraybackslash\hspace{0pt}}m{#1}}
\newcolumntype{R}[1]{>{\raggedleft\let\newline\\arraybackslash\hspace{0pt}}m{#1}}

\begin{document}

\begin{titlepage}
\title{\Large Competitive Agentic Shopping May Hurt Consumers}
\author{Ziqian Ding\thanks{Carnegie Mellon University, ziqiand@andrew.cmu.edu} \and Runshan Fu\thanks{New York University, rf2583@stern.nyu.edu} \and Zhaohui (Zoey) Jiang\thanks{Carnegie Mellon University, zhaohuij@andrew.cmu.edu} \and Kannan Srinivasan\thanks{Carnegie Mellon University, kannans@andrew.cmu.edu}}
\date{}
\maketitle

\begin{abstract}
\noindent LLM shopping agents can help consumers discover products, assess product fit, and increasingly purchase on their behalf. However, we show that they need not benefit consumers when sellers strategically choose whether to grant agents access and then set prices accordingly. We model competition between a well-known and a lesser-known seller, comparing \emph{assistance mode}, where agents advise consumers, with \emph{delegation mode}, where agents select and purchase products on consumers' behalf. Sellers' access decisions determine what information agents can provide and, under delegation, which products they can purchase. Sellers may withhold access to limit product comparison and soften price competition, while better fit information increases perceived product differentiation and can also weaken competition. The resulting higher prices and lost matching opportunities can outweigh the agent's informational benefits. Consumers are weakly worse off than without an agent unless both sellers grant access, and delegation can further reduce consumer surplus relative to assistance, while requiring higher agent accuracy to sustain access from both sellers. Even when both sellers grant access, consumers can be best served by the least accurate agent that keeps both sellers accessible, rather than the most accurate agent. These findings suggest that policies to protect consumers should jointly address agent accuracy and multi-seller access, while accounting for the mode of agent use. 

\bigskip
\end{abstract}

\setcounter{page}{0}
\thispagestyle{empty}
\end{titlepage}
\pagebreak \newpage

\doublespacing
\section{Introduction}

Consumers increasingly use LLM shopping agents to search for products, compare alternatives, and make purchasing decisions. In a 2025 Adobe survey of approximately 5,000 U.S. consumers, 39\% reported that they had used generative AI for online shopping, including product research and recommendations \citep{adobe2025AIShopping}. In these applications, agents primarily provide information and recommendations. Meanwhile, their role has also expanded to purchase execution. Amazon's ``Buy for Me'' uses an AI agent to complete purchases on third-party websites \citep{amazon2025BuyForMe}, while Google's Agent Payments Protocol facilitates purchases made in the consumer's absence \citep{google2025AgentPaymentsProtocol}. Thus, we distinguish two modes of agent use: \emph{assistance mode}, in which consumers receive information and retain purchasing authority, and \emph{delegation mode}, in which they authorize agents to select and purchase products without further confirmation \citep{waller2026AIAgentPayments}.\footnote{This ``delegation'' notion is forward-looking. Services such as OpenAI's Instant Checkout and Perplexity's ``Buy with Pro'' integrate purchases into AI interfaces but require consumer confirmation of the specific purchase \citep{openAI2025InstantCheckout, verge2024PerplexityBuy}. We study the consequences when consumers transfer purchasing authority to agents, rather than seek to explain a particular existing service.}

These LLM shopping agents can help consumers discover products they might otherwise overlook and interpret product information in light of their needs. Broader discovery expands the alternatives consumers can compare and can intensify price competition, while more accurate fit assessments help consumers identify products better suited to them. Agents can even help niche sellers reach consumers who do not already know their products.

However, these anticipated benefits depend on shopping agents' access to product information and, when they execute purchases, to sellers' transaction systems. Sellers can facilitate or seek to restrict such access, and such decisions are already evident in practice. Some sellers facilitate discovery and purchases through integrations with third-party AI shopping services, as illustrated by OpenAI and Shopify's announced expansion of shopping within ChatGPT \citep{openAI2025InstantCheckout, shopify2025ChatGPTCommerce}. Others restrict access---brands have sought exclusion from Amazon's ``Buy for Me'' agentic shopping service, and Amazon sued Perplexity over its agent's access to Amazon's platform \citep{smith2026AmazonBuyForMe, reuters2025AmazonPerplexity}. These access decisions can reshape competition and sellers’ pricing incentives. Whether the informational benefits of shopping agents translate into gains for consumers and sellers is therefore unclear once sellers strategically choose access.

In this paper, we address three research questions: First, how do sellers' strategic access decisions to LLM shopping agents affect consumer welfare, relative to a market without an LLM shopping agent? Second, how do these decisions and outcomes differ between assistance mode and delegation mode, which give agents different levels of purchasing autonomy? Third, how does the agent's accuracy in fit information affect these outcomes, and what level of accuracy is optimal for consumers and sellers?

As a preview, our study yields three central insights. LLM shopping agents can reduce consumer surplus despite their informational benefits when sellers strategically choose access. Consumers may face even greater losses when they delegate purchases to agents rather than use shopping agents for assistance. Moreover, improving agent accuracy can sometimes reduce consumer surplus.

Specifically, we develop a Hotelling duopoly model with an incumbent known to all consumers and a niche firm known to only a fraction of them.\footnote{Hereafter, we use `seller' and `firm' interchangeably.} Consumers know their needs but cannot perfectly assess how well each product fits them. An exogenous share of consumers uses
an independent shopping agent, while the remaining consumers shop without it (non-adopters). Each seller first decides whether to grant the agent access; sellers then set prices, each charging a uniform price to agent users and non-adopters. Access serves two purposes: it allows the agent to introduce the firm's product to users who do not already know it and to improve users' fit assessments. The improvement in fit information grows with the agent's accuracy and is larger when both firms grant access. Under assistance mode, consumers can still buy an already known product whose seller withholds access to the agent. Under delegation mode, the agent aims to maximize the consumer's expected utility but can purchase only from accessible sellers. 
We characterize firms’ equilibrium access and pricing decisions and evaluate their implications for consumer surplus and firm profits relative to a market without AI agents.

We first examine sellers' equilibrium access decisions under assistance mode. We find that the incumbent always grants access, but the niche firm withholds it when agent accuracy is low. Two opposing forces explain these decisions. Seller granting access has a \emph{fit information effect}: it gives consumers a sharper sense of which product fits them better, making them less sensitive to price differences and allowing both firms to charge more. The incumbent benefits because its access improves information without changing awareness of its already familiar product. The niche firm granting access also creates a \emph{discovery effect}: agent users who previously knew only the incumbent can now compare the two products. The niche firm reaches more consumers, but with more consumers comparing, the incumbent competes more aggressively for its previously captive customers, pushing the prices down for both sellers. The niche firm therefore grants access only when agent accuracy is sufficiently high for the fit information effect to offset the competitive pressure from the discovery effect.

We next examine sellers’ equilibrium access decisions under delegation mode. Sustaining access from both firms (bilateral access) requires a more accurate agent than under assistance mode, even though a firm that withholds access loses all purchases made through the agent. 
The reason is that a firm that stays out now leaves all agent users, not only those unaware of it, captive to its rival. Because the rival charges all consumers a uniform price, these captive users make the rival reluctant to cut its price, which in turn lets the excluded firm charge more to the consumers it still serves. Granting access gives this up, and both firms must then compete for agent users. More accurate fit information makes agent users less sensitive to price differences and mitigates the competitive pressure when both sellers grant access. Consequently, both firms grant access only at a higher agent accuracy threshold under delegation mode than under assistance mode.

We then turn to consumer welfare. When only one firm grants access, consumers never gain relative to a market without an agent. 
Under assistance mode, that firm is the incumbent. Agent users get better fit information but discover no new products, so only those who already know both sellers make better matches. Prices, however, rise for all consumers, including those who do not use the agent, and the higher payments exceed the matching gains. Under delegation mode, one-sided access also hurts consumers: agent users cannot choose between products, and the accessible seller’s captive customers support higher prices. One-sided access is thus more harmful under delegation mode and, as shown above, arises over a wider range of agent accuracy. At identical parameters, consumers are therefore never better off under delegation mode than under assistance mode, and are equally well off only when both modes sustain bilateral access.

Even bilateral access does not guarantee that consumers gain. Interestingly, we find that higher agent accuracy can reduce consumer surplus. When both firms grant access, a more accurate agent improves product matches, but it also softens price competition, so consumers pay more. Which effect dominates depends on consumers’ baseline fit information, that is, how accurately they assess fit without the agent. If it is sufficiently accurate, consumer surplus is highest with an agent just accurate enough to sustain bilateral seller access. A further improvement in agent accuracy can raise seller equilibrium prices by more than it improves product matches, thereby hurting consumers.

Moreover, we find that consumer adoption of the agent shapes firm access incentives and consumer welfare. Greater consumer adoption of the agent raises the accuracy required to sustain bilateral access in either mode. Under assistance mode, niche access creates more comparison shoppers, which intensifies price competition. Under delegation mode, greater consumer use strengthens the pricing protection supported by captive purchases, making firms less willing to restore comparison. A higher share of consumers using the agent can also reduce consumer surplus. With incumbent-only access under assistance mode, it amplifies the price increases supported by better fit information; with one-sided access under delegation mode, it makes more purchases captive. Greater consumer use can also induce seller exit by raising the access thresholds to sustain bilateral access, which causes a loss in consumer welfare.

Finally, we examine the consequences for firms. We find that a firm can voluntarily grant access and still earn less than it would without an agent. Under assistance mode, the incumbent's access improves fit information and supports its margin for any fixed access decision by the niche firm. However, niche access exposes previously captive incumbent customers to competition. The incumbent can therefore lose sales and face lower prices, so its profit can fall below the no-agent level. If it withholds its own access, it cannot reverse niche discovery and only gives up the additional fit information. The niche firm, by contrast, earns at least its no-agent profit under assistance mode. Under delegation mode, both firms gain relative to the no-agent scenario.

The most accurate feasible agent also need not maximize total firm profit. As agent accuracy rises, a seller that previously withheld access may choose to grant it. More consumers can then compare the products, so firms compete more intensely and charge lower prices. The resulting profit loss can exceed the gains from further improvements in accuracy. Thus, consumers can benefit most from agent accuracy just high enough to secure access from both sellers, whereas firms can earn more at agent accuracy just low enough to keep one seller out.

Our contribution is to show how firms' strategic access decisions change competition and can overturn the consumer benefits of shopping agents. We distinguish assistance mode from delegation mode and examine how transferring purchasing authority to the agent changes sellers' access incentives, consumer welfare, and firm profits. We further characterize how access incentives respond to agent accuracy and consumer adoption, and explain why even when agents act in consumers' interests, more autonomous, more accurate, or more widely used agents need not deliver greater consumer surplus.

Our findings provide important policy implications for consumer protection in LLM agentic shopping. Policies should not focus on agents alone, because sellers may strategically decide whether to grant access. Instead, policies should govern seller access and agent accuracy jointly: the benefits of better information depend on which products remain accessible. This is particularly important under delegation mode, where access restrictions directly limit the products agents can purchase on consumers' behalf. Consumer-optimal accuracy can also differ across product categories depending on consumers' baseline fit information and may change as consumer adoption of the agent expands. Moreover, agent accuracy that increases firm profits need not benefit consumers, and firms' pricing responses can affect even those who shop without an agent.

The rest of the paper is organized as follows. Section~\ref{sec:literature} discusses related literature. Section~\ref{sec:model} introduces the model. Section~\ref{sec:analysis} presents the analysis. Section~\ref{sec:conclusion} discusses policy implications, limitations, and future research.

\section{Related Literature}\label{sec:literature}

To begin with, our paper contributes to research on seller participation in shopping intermediaries. \citet{iyerPazgal2003} study retailers' decisions to join an Internet shopping agent that expands their reach and facilitates price comparison, showing that some retailers prefer to remain outside and serve loyal consumers. \citet{bayeMorgan2001} examine firms' listing decisions through an information gatekeeper. Other related research studies how comparison-site commissions affect prices \citep{ronayne2021}, how platform search interacts with direct purchasing \citep{wangWright2020}, and how intermediaries design search environments \citep{dukesLiu2016}. We extend this stream of literature in two directions. First, we show how fit learning changes participation incentives---more accurate fit assessments soften price competition, making sellers more willing to grant access despite the competitive pressure from broader discovery. Second, we show that purchasing delegation can discourage access. A seller can prefer to leave delegated purchases to its rival because the rival's captive customers support higher prices on the seller's remaining direct sales.

Our analysis also relates to research on information provision and product-market competition. Models of targeted advertising examine how firms choose which consumers to inform and how intensively to reach them \citep{roy2000StrategicSegmentation, moorthyTehrani2023Targeting, iyerSobermanVillasBoas2005}. Research on product discovery and prominence studies how consumers encounter alternatives \citep{armstrongVickersZhou2009, brynjolfssonHuSmith2006}, while work on advertising content and fit revelation examines how information helps consumers evaluate products \citep{andersonRenault2006, anandShachar2009, guXie2013}. Recommender-system research studies competing sellers' responses to recommendation and ranking rules \citep{li2018recommender, zhou2023competing, qiu2025personalization}, the coordination of pricing and recommendations by a seller or retailer \citep{bergemannozmen2006, leietal2025}, and competing firms' choices of recommendation informativeness \citep{peitzsobolev2026}. We connect these perspectives through sellers' decisions to supply information to a shared shopping agent serving an existing user population. Product discovery expands comparison, while more accurate fit assessments make consumers less sensitive to price differences. Sellers' access decisions jointly determine the agent's product coverage and the accuracy of its comparisons, with bilateral access providing better fit information than one-sided access. This interaction explains why additional exposure can reduce a niche seller's profit and why better matching can coexist with lower consumer surplus: discovery puts pressure on margins, while fit learning supports price increases that can outweigh consumers' matching gains.

In addition, our comparison of assistance and delegation modes contributes to research on delegated decision making and market intermediation. Work on optimal delegation and delegated search examines how a principal should structure an agent's discretion and incentives when their information or objectives differ \citep{alonsoMatouschek2008OptimalDelegation, armstrongVickers2010DelegatedProjectChoice, kleinbergKleinberg2018DelegatedSearch, zorcEtAl2025DelegatedSearch}. Related algorithmic research studies how delegates should be designed for the tasks humans choose to hand off \citep{greenwoodEtAl2025AlgorithmicDelegates}. Market-intermediation research examines how outsourced search and commission-based steering affect competition and buyer welfare \citep{salz2022Intermediation, tehWright2022IntermediationSteering}, and how seller competition shapes equilibrium platform choices \citep{karleEtAl2020Segmentation, edenEtAl2024PlatformEquilibrium}. We contribute by showing that delegation can discourage seller access and lower consumer surplus even when the agent acts in consumers' interests. Under delegation mode, withholding access leaves agent users captive to the accessible rival. Because the rival charges the same price to agent users and non-adopters, these captive purchases weaken its incentive to cut prices, protecting the excluded seller's margins on direct sales. Sellers can therefore prefer to forgo delegated purchases, restricting the agent's feasible purchases in equilibrium.

Finally, our paper contributes to the emerging literature on AI shopping agents. Empirical studies document consumers' use of shopping assistants and the performance of LLM referrals relative to traditional digital channels \citep{yanEtAl2026ShoppingAssistant, kaiser2026frontiers}. Computational studies evaluate agents' ability to navigate shopping environments, choose products, and interact with seller agents, examining task performance, choice biases, and vulnerability to manipulation \citep{yao2022WebShop, allouahEtAl2025AIShopping, bansalEtAl2025MagenticMarketplace}. Agent-design models optimize preference elicitation, recommendation sets, or the timing of delegated purchases \citep{caoHu2026SolicitThenSuggest, fuHu2026StrategicBuyingAgents}, while \citet{calvanoEtAl2026AgenticCompetition} review the competitive implications of delegating buying and selling decisions to algorithms. Closely related to our analysis, \citet{lucierEtAl2026AgenticMarkets} show that more informative consumer search enabled by AI tools can weaken price competition and reduce consumer surplus. We build on this insight by making seller access to LLM shopping agents an equilibrium response to agent accuracy and purchasing authority. Greater agent accuracy can induce a previously inaccessible seller to participate, restoring comparison and intensifying price competition. Consumer surplus therefore depends on both the quality of information within an access profile and the access profile that sellers sustain. We show that consumers can benefit most from agent accuracy just sufficient to secure bilateral access, whereas firms can earn more at agent accuracy just low enough to keep one seller out. These outcomes arise because agent accuracy changes both how consumers evaluate accessible products and which sellers choose to make their products accessible.

\section{Model Setup}
\label{sec:model}

Consider two firms competing in a market with horizontally differentiated products. The firms first decide whether to grant access to an LLM shopping agent and then set prices. We study how firms' access decisions shape competition when the agent helps consumers discover products and assess product fit. When consumers also delegate purchasing to the agent, access determines which products it can buy on their behalf. We first describe the market before the agent is introduced, then the agent's technology, and finally the two modes of agent use and the timing of the game.

\subsection{The Pre-Agent Market and Product-Fit Information}
\label{subsec:environment}

Two firms offer horizontally differentiated products and have zero marginal cost. Firm $B$ is an incumbent known to every consumer, while firm $N$ offers a niche product known to only a fraction $\alpha\in(0,1)$ of consumers. Thus, before the agent is introduced, the fraction $\alpha$ of consumers can choose between both products, while the remaining consumers know only the incumbent's product. This awareness asymmetry allows us to distinguish the two informational benefits of agent access: access can improve fit assessments for either firm, but only niche access can introduce consumers to a previously unknown product.

We represent product differentiation using a Hotelling line, with the incumbent located at zero and the niche firm at one. A unit mass of consumers is uniformly distributed over $[0,1]$. Each firm $j\in\{B,N\}$ sets a price $p_j>0$. A consumer's true utilities from the incumbent, the niche product, and the outside option are
\[
u_B(x)=v-p_B-tx,\qquad
u_N(x)=v-p_N-t(1-x),\qquad
u_0=0,
\]
where $v>0$ is category value, $x\in[0,1]$ is the consumer's location, and $t>0$ measures horizontal differentiation. A location closer to a firm's endpoint indicates a better fit with its product.

Consumers know their own needs, but they may be uncertain about how well each product will serve those needs. For example, a laptop buyer knows her workload but must interpret product descriptions, specifications, and reviews to assess which configuration will serve it better. This uncertainty about the match between product attributes and consumer preferences is \textit{product-fit uncertainty} \citep{dimoka2012product, hong2014product}.

We capture product-fit uncertainty by assuming that the consumer does not observe her true location before purchase, following models of match information in which consumers learn their fit with a product only through the information they receive \citep{lewisSappington1994, andersonRenault2006}. Here, location summarizes how her needs translate into relative fit with the two products. Knowing her needs therefore does not imply knowing her location. Let $X\sim U[0,1]$ denote the true location and $x$ its realization. Before purchasing, the consumer observes a \textit{fit assessment} $Z$ that provides information about $X$. 

We adopt the “truth-or-noise” information structure of \citet{lewisSappington1994}, \citet{johnsonMyatt2006}, and \citet{lobelMoreiraMouchtaki2025}: for any accuracy $\eta\in(0,1]$, the assessment reflects the consumer's true fit with probability $\eta$ and is otherwise an independent draw from the population distribution of fit. 
The uninformative assessment can represent, for example, an assessment based on reviews by consumers whose needs and preferences are unrelated to hers. Formally,
\begin{equation}
 Z=\begin{cases}
 X,&J=1,\\
 U,&J=0,
 \end{cases}
 \qquad J\sim\operatorname{Bernoulli}(\eta),\quad
 U\sim U[0,1],\quad (J,U)\perp X,
 \label{eq:fit-assessment}
\end{equation}
where $J$ indicates whether the assessment is truthful and $U$ is an independent draw from the uniform distribution, with $J$ and $U$ independent. The consumer observes $Z$ and knows its accuracy $\eta$, but does not observe $J$. Because truthful and uninformative assessments have the same marginal distribution, she cannot tell which she has received. This specification lets accuracy govern how informative assessments are without systematically favoring either product. Given an assessment $Z=z$, her posterior expected location is
\begin{equation}
 M_\eta(z)\equiv\mathbb E[X\mid Z=z]
 =\frac12+\eta\left(z-\frac12\right).
 \label{eq:posterior-fit}
\end{equation}
The posterior expected location is a weighted average of the reported location $z$ and the prior mean $1/2$. In other words, the more accurate the assessment, the more weight the consumer places on it when evaluating product fit. A less accurate assessment leaves her expected location closer to the midpoint. 
However, Bayesian updating does not guarantee that the consumer can always correctly rank the products’ true fit. For example, an uninformative assessment with $z<1/2$ implies $M_\eta(z)<1/2$, so she expects the incumbent to be a better match, even though her true location may satisfy $x>1/2$, making the niche product the better match.

A consumer chooses among the products she knows and the outside option to maximize expected utility. Her expected utilities are
\[
\mathbb E[u_B\mid Z]=v-p_B-tM_\eta(Z),\qquad
\mathbb E[u_N\mid Z]=v-p_N-t(1-M_\eta(Z)),\qquad u_0=0.
\]
The consumer evaluates these expressions at the baseline accuracy $\eta_0\in(0,1)$ when shopping without the agent. After purchase, utility is realized according to her true fit $x$. We evaluate consumer surplus using this realized utility.

\subsection{The LLM Shopping Agent}
\label{subsec:agent}

When an independent LLM shopping agent operated by neither firm becomes available, each firm $i\in\{B,N\}$ chooses whether to provide access before setting its price. Let $A_i\in\{0,1\}$ denote its access decision, where $A_i=1$ means that firm $i$ grants access, and let $A=(A_B,A_N)$ denote the access profile. An exogenous share $s\in(0,1)$ of consumers uses the agent for shopping (adopters), while the remaining $1-s$ consumers do not use the agent (non-adopters). We assume that adoption, baseline awareness of the niche product, and the consumer's true location $x$ are independent. This isolates the effects of agent use from differences in consumers' preferences and prior awareness.\footnote{Large-scale U.S. survey evidence shows that generative-AI use varies with broad user characteristics such as education and occupation \citep{bick2026rapid}, whereas research on limited consideration sets finds that product-specific awareness is strongly shaped by advertising and market exposure \citep{goeree2008limited, honka2017advertising}. Neither force has an evident connection to where a consumer's tastes fall within the category.}

Granting access affects adopters through two channels. The first is \emph{product discovery}. Access makes a firm's product information available to the agent, allowing it to surface the product even when the consumer would not have searched for the firm directly \citep{reuters2025aishopping}. We capture this channel by assuming that all adopters become aware of any firm that grants access. Because everyone already knows the incumbent, only the niche firm's access expands consumers' awareness sets among adopters. Discovery plays a role similar to lower search costs in search models in that it expands the set of products consumers can compare. We represent this friction through a simple awareness constraint: known products can be compared at no cost, whereas unknown products remain outside consumers’ consideration sets. We do not explicitly model consumers’ search effort.

The second channel is improved \emph{fit assessment accuracy}. The agent interprets product descriptions, specifications, and reviews in light of the consumer's needs to help her assess product fit. This role is consistent with evidence that recommendation and comparison tools can help consumers identify products that better match their preferences \citep{haubl2000consumer, wan2024product}. Access to one firm's product information allows the agent to assess that product against the consumer's needs and offer helpful fit information. Access to both firms' information allows a direct comparison of their attributes and relative fit, providing even more precise fit information.

We model these informational gains using the assessment structure in Equation~\eqref{eq:fit-assessment}. Adopters receive an assessment with accuracy $\eta_1=\kappa\eta_0$ when one firm grants access and $\eta_2=\kappa^2\eta_0$ when both firms grant access. This specification is a parsimonious way to capture the additional information available with each seller's access using a single accuracy parameter $\kappa$. We restrict $\kappa$ to $\mathcal K(\eta_0)=[1,1/\sqrt{\eta_0}]$ so that $\eta_2\leq1$. A higher $\kappa$ means greater agent accuracy. We treat agent accuracy $\kappa$ as a design parameter that the agent providers control. Firms take it as given when choosing access and prices, and Sections~\ref{subsec:consumer-welfare-design} and \ref{subsec:firm-profits-design} examine what level of accuracy would be chosen to maximize consumer surplus, as a regulator might, and what level firms would prefer.

\subsection{Modes of Agent Use and Timing}
\label{subsec:modes}

We study two modes of agent use, $m\in\{a,d\}$: assistance mode leaves purchasing authority with the consumer, while delegation mode transfers it to the agent. The mode is exogenous, and firms choose access and prices under the given mode.

Under \emph{assistance mode} ($m=a$), the agent provides product information, and the consumer makes the purchase decision. A seller grants access by making its product data available to the agent, for example through a data feed or by permitting web crawling. The agent can introduce adopters to previously unknown products and sharpen their fit perception, but it does not restrict what they can buy.  
After receiving the agent's information, an adopter compares all products in her awareness set and makes the purchase decision herself. A product she already knows stays available to her even if its seller withholds access.

Under \emph{delegation mode} ($m=d$), the agent makes the purchase decision to maximize the consumer's expected utility using the same fit assessment, but it can transact only with firms that grant access. Here, access entails further enabling purchases through a checkout integration with the agents, such as OpenAI's Instant Checkout. The outside option remains available. When only one firm grants access, adopters buy only its product, even if they already know the excluded product. Having delegated the purchase, they do not step in to buy the excluded product themselves. They are therefore captive to the accessible firm within the product market. When both firms grant access, the two modes provide the same information and purchase options, and hence yield the same choices at given prices. If neither firm grants access, consumers shop directly using their baseline awareness and fit assessments under either mode.

The game has three stages. In the first stage, firms simultaneously choose whether to grant access. In the second stage, after observing the access profile $A$, they simultaneously set prices. Each firm charges a uniform price to consumers shopping with and without the agent.\footnote{This assumption is consistent with retailers' pricing policies regarding AI shopping agents. For example, Walmart explicitly states that AI agents see the same prices as human shoppers \citep{walmart2026AgentShopping}. OpenAI's announcement of Instant Checkout also states that the service does not affect prices paid by users \citep{openAI2025InstantCheckout}. 
} In the third stage, consumers or their agents observe prices and make purchase decisions using the information and choice sets described above. Consumers choose for themselves under assistance mode, while the agent chooses for adopters under delegation mode whenever at least one firm grants access. Non-adopters shop directly in either mode. Firms maximize profit, and we solve the game by backward induction. We assume that firms grant access when indifferent.

We focus on the interior, fully covered market: every consumer purchases a product, and both sellers attract some of the consumers who compare them. Economically, this describes a product category in which both sellers compete for a group of comparison shoppers, rather than each serving a separate segment. 
Appendix~\ref{app:global-window} gives the parameter restrictions supporting this region.\footnote{Focusing on this region keeps market coverage and the pricing regime fixed across modes, access profiles, and feasible levels of accuracy. Subsequent differences in prices and consumer welfare can therefore be attributed to product discovery, fit information, and transaction feasibility rather than to changes in category purchases or pricing regimes. Outside this region, the nature of pricing itself changes: prices become anchored by consumers' reservation values rather than by competition.}

\section{Analysis}
\label{sec:analysis}

In this section, we analyze firms' access and pricing decisions when an LLM shopping agent is available, under assistance mode and delegation mode. We first solve for prices under a given access profile and then characterize firms' access decisions. We use the resulting equilibria to examine consumer welfare, firm profits, and the agent accuracy that maximizes each of these outcomes.

\subsection{Seller Access under Assistance Mode and Delegation Mode}
\label{subsec:access-comparison}

With both firms granting access, assistance mode and delegation mode yield identical information, purchase options, and market outcomes. Yet firms may make different access decisions across agentic modes because withholding access has different consequences for their sales and prices. To understand these incentives, we first examine the pricing equilibrium for a given access profile, then characterize access under each mode and compare the resulting equilibria. 

\begin{lemma}[Equilibrium Prices]\label{lem:pricing-main}
In the interior, fully covered region, equilibrium prices for a given mode and access profile are
\begin{equation}
p_B^*=\frac{t\eta_0(3+\delta)}{3b},\qquad
p_N^*=\frac{t\eta_0(3-\delta)}{3b}.
\label{eq:pricing-main}
\end{equation}
Here $\delta=c_B-c_N$ measures the imbalance in captive demand, with $c_i$ denoting firm $i$'s captive customer mass. The term $b=\sum_g m_g\eta_0/\eta_g$ measures comparison demand's aggregate price sensitivity. The sum runs over adopters and non-adopters who can compare both products, with $m_g$ and $\eta_g$ denoting each group's mass and assessment accuracy.
\end{lemma}

Lemma~\ref{lem:pricing-main} shows how captive demand and comparison demand shape prices: captive consumers buy from one firm regardless of price, while comparison shoppers choose between the two. The firm with more captive customers charges the higher price, because it has less incentive to cut its price to attract comparison shoppers. Holding the captive-demand imbalance $\delta$ fixed, lower price sensitivity $b$ allows both firms to charge more. The LLM shopping agent can change these demand conditions through two forces: \emph{fit information}, which changes how price-sensitive comparison shoppers are, and \emph{exposure}, which changes the share of captive and comparison shoppers.

Better fit information softens price competition among consumers who compare products. More accurate assessments make posterior expected locations more dispersed, as Equation~\eqref{eq:posterior-fit} shows. Intuitively, it demonstrates that a consumer who cannot tell which product suits her will switch for a small discount, while one who is confident of her fit will not. Better information makes more consumers of the second kind, so a price cut wins fewer customers and both firms prefer higher prices. 
Holding access fixed, greater agent accuracy reduces $b$ and raises both prices whenever adopters use the agent to compare products.\footnote{The own-price demand slope in the interior region is $-b/(2t\eta_0)$. We suppress mode and access-profile indices; Table~\ref{tab:profile-objects} gives $\delta$ and $b$ for each case.} Both firms earn higher profits because their aggregate market shares remain unchanged.\footnote{Equilibrium demands are $D_B^*=(3+\delta)/6$ and $D_N^*=(3-\delta)/6$. Accuracy does not change $\delta$ within an access profile, although it can change which consumers buy each product. Appendix~\ref{app:outcome-proofs} derives the pricing and demand results.} Under one-sided delegation, however, only non-adopters who know both products compare sellers, and their assessment accuracy remains $\eta_0$. Thus, $b=(1-s)\alpha$ is independent of agent accuracy, as is $\delta$ when access is fixed. In this case, prices and profits do not vary with agent accuracy.

Exposure changes which products consumers can consider or purchase. Under assistance mode, it operates through product discovery; under delegation mode, it also operates through purchase availabilities. Discovery turns agent users who previously knew only the incumbent into comparison shoppers, whereas one-sided access under delegation mode makes all agent users captive to the firm granting access. These changes have two effects. The \emph{sales effect} changes which consumers a firm can potentially serve, through its captive demand imbalance $\delta$. The \emph{competition effect} changes how many consumers compare sellers rather than remain captive, affecting price sensitivity, through $b$. 
Firms' access decisions depend on how these sales and competition effects interact with fit information to affect their profits.

\begin{lemma}[Equilibrium Access under Assistance Mode]\label{res:L2}

Under assistance mode, the incumbent grants access regardless of the niche firm's decision. There is a threshold $\underline\kappa^{a}>1$ such that the unique equilibrium is
\[
(A_B,A_N)=
\begin{cases}
(1,0),&1\leq\kappa<\underline\kappa^{a},\\
(1,1),&\kappa\geq\underline\kappa^{a}.
\end{cases}
\]
\end{lemma}

Under assistance mode, the incumbent always grants access, while the niche firm does so only when the agent is sufficiently accurate. Incumbent access improves fit information without changing exposure, because everyone already knows its product. It reduces $b$ while leaving $\delta$ unchanged, allowing both firms to charge more and earn higher profits. The incumbent therefore grants access regardless of the niche firm's decision.\footnote{At $\kappa=1$, the incumbent is indifferent and grants access under the tie-breaking rule.}

For the niche firm, being discovered also means being compared: greater exposure hence expands its reach but also intensifies price competition. Its access introduces the product to adopters who previously knew only the incumbent. Discovery reduces the incumbent's captive-demand advantage $\delta$ and increases the mass of comparison shoppers, which raises $b$ when assessment accuracy is held fixed. At given prices, this gives the niche firm an opportunity to win new customers. However, the incumbent responds to the loss of captive customers by competing more aggressively for their purchases and lowering the price. The resulting pressure on the niche firm's price reduces the margin it earns on existing customers as well as new ones. Thus, the gain from reaching more consumers need not translate into higher profit.

In other words, the niche firm can benefit from consumers who are unaware of its product. These consumers support a higher incumbent price: cutting that price would sacrifice revenue on customers who would buy from the incumbent anyway. The higher incumbent price, in turn, allows the niche firm to charge more to consumers who know both products. Discovery gives up some of this pricing protection and therefore could hurt profits. Meanwhile, better fit information makes access worthwhile by reducing the price sensitivity of both existing and newly informed comparison shoppers. Once this benefit is sufficiently large, at $\kappa\geq\underline\kappa^{a}$, the niche firm grants access.

\begin{lemma}[Equilibrium Access under Delegation Mode]\label{res:L3}

Under delegation mode, there are thresholds $1<\underline\kappa_N^{d}<\underline\kappa_B^{d}$ such that the pure access equilibria are
\[
(A_B,A_N)\in
\begin{cases}
\{(1,0),(0,1)\},&1\leq\kappa<\underline\kappa_N^{d},\\
\{(0,1)\},&\underline\kappa_N^{d}\leq\kappa<\underline\kappa_B^{d},\\
\{(1,1)\},&\kappa\geq\underline\kappa_B^{d}.
\end{cases}
\]
\end{lemma}

Under delegation mode, either firm may withhold access, including the incumbent. The exposure effect now depends on the rival's access decision. First consider a firm whose rival withholds access. By granting access alone, it becomes the only seller available to adopters and captures all delegated purchases. Capturing adopters shifts the captive-demand imbalance $\delta$ in the firm's favor, while removing them from comparison reduces $b$. Both changes raise its equilibrium price, and the gain in captive demand also expands its customer base. Either firm therefore grants access when its rival withholds it.

The incentive changes when the rival gives access. Withholding access leaves all adopters captive to the rival and confines comparison to non-adopters who know both products. Relative to joining, this shifts the captive-demand imbalance $\delta$ toward the rival, but also reduces $b$, softening price competition on the excluded firm's remaining sales. Because the rival charges the same price to adopters and non-adopters, cutting its price to attract direct customers would also reduce revenue from captive delegated purchases. This discourages price cuts and supports higher margins on the excluded firm's direct sales. Granting access would let the excluded firm compete for adopters, but it would also make all adopters comparison shoppers and therefore increase $b$. This gives both sellers a stronger incentive to cut prices. An excluded firm can therefore prefer the higher margins supported by its rival's captive customers to the additional sales available through the agent. Greater assessment accuracy makes these shoppers less price-sensitive, limiting the increase in $b$ and the resulting pressure on prices. With sufficiently accurate assessments, the firm is willing to grant access despite the comparison it restores. In short, a firm excluded from the agent benefits from the softer competition its rival's captive customers create, so joining must pay more than that: each firm grants access if its rival withholds it, and shares access only if the agent is accurate enough.

The incumbent requires greater agent accuracy to grant access than the niche firm because it has a larger direct business to protect. Even when excluded from delegated purchases, it keeps non-adopters who do not know the niche product, whereas an excluded niche firm can sell only to non-adopters who already know it. The incumbent therefore has more existing sales on which to preserve a high margin. The opportunity to compete for adopters is more attractive to the niche firm than to the incumbent, so the niche firm is willing to grant access at a lower agent accuracy.

These incentives explain the three equilibrium regions. At low agent accuracy, $1\leq\kappa<\underline\kappa_N^{d}$, neither firm wants to join an accessible rival, but each wants access when the rival withholds it. Either one-sided outcome is therefore an equilibrium. At intermediate agent accuracy, $\underline\kappa_N^{d}\leq\kappa<\underline\kappa_B^{d}$, the niche firm would join an accessible incumbent, but the incumbent still prefers to withhold access when the niche firm grants it. Niche-only access is the unique equilibrium: the widely recognized incumbent voluntarily leaves delegated purchases to its less-known competitor. At high agent accuracy, $\kappa\geq\underline\kappa_B^{d}$, fit information sufficiently softens competition for both firms to grant access. Appendix~\ref{app:access} gives the exact thresholds and profit comparisons.\footnote{Each accuracy region is intersected with the feasible interval $\mathcal K(\eta_0)=[1,1/\sqrt{\eta_0}]$. A threshold above the feasible upper bound cannot be reached.}

\begin{figure}[htbp]
\centering
\includegraphics[width=\linewidth]{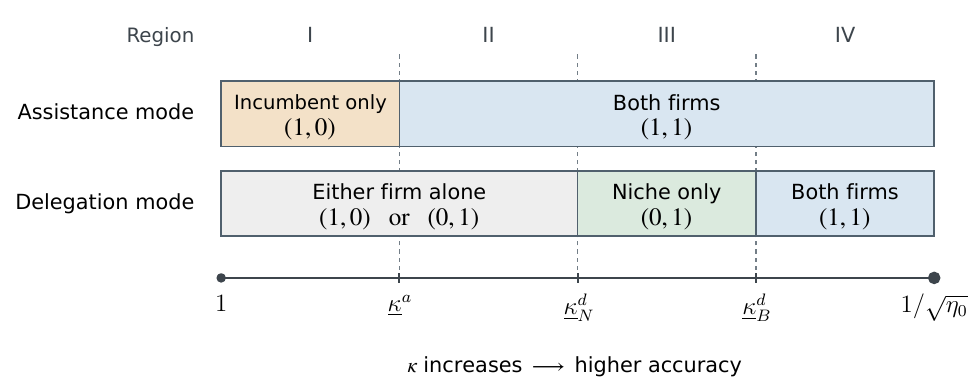}
\caption{Equilibrium Access Across Assistance and Delegation Modes}
\label{fig:access-comparison}
\begin{minipage}{\linewidth}\footnotesize
\textit{Note:} The schematic shows $\underline\kappa_B^{d}<1/\sqrt{\eta_0}$; interval widths are illustrative.
\end{minipage}
\end{figure}

\begin{proposition}[Access across Modes]\label{res:P1}

The access thresholds satisfy
\[
1<\underline\kappa^{a}<\underline\kappa_N^{d}<\underline\kappa_B^{d}.
\]
At identical parameters, the four regions in Figure~\ref{fig:access-comparison} give:
\begin{enumerate}
\setlength{\itemsep}{2pt}\setlength{\parskip}{0pt}
\item[\textup{I.}] $1\leq\kappa<\underline\kappa^{a}$: only the incumbent grants access under assistance mode; either seller alone can grant access under delegation mode.
\item[\textup{II.}] $\underline\kappa^{a}\leq\kappa<\underline\kappa_N^{d}$: both grant access under assistance mode; either seller alone can grant access under delegation mode.
\item[\textup{III.}] $\underline\kappa_N^{d}\leq\kappa<\underline\kappa_B^{d}$: both grant access under assistance mode; only the niche firm grants access under delegation mode.
\item[\textup{IV.}] $\kappa\geq\underline\kappa_B^{d}$: both firms grant access under both modes.
\end{enumerate}
Thus bilateral access requires greater agent accuracy under delegation mode.
\end{proposition}

Proposition~\ref{res:P1} shows that greater purchasing autonomy makes bilateral access harder to sustain. This may seem surprising: because withholding access under delegation mode means losing all delegated purchases, firms might be expected to have a stronger incentive to participate. However, losing these purchases also makes adopters captive to the accessible rival, which changes how both firms price.

To see why incumbent-only access ceases to be an equilibrium at a lower agent accuracy under assistance mode ($\underline\kappa^{a}<\underline\kappa_N^{d}$), consider the niche firm's incentive to join when the incumbent grants access. Under assistance mode, adopters who already know both products compare them regardless of the niche firm's access decision. Niche access introduces competition only for adopters who previously knew only the incumbent. Under delegation mode, however, withholding access makes all adopters captive to the incumbent, so granting access introduces competition for the entire adopter segment. Although access also allows the niche firm to regain delegated sales, it gives up the higher margins that captive demand at the incumbent supports on its direct sales. At the assistance-mode threshold, these additional sales are insufficient to compensate for the loss of margins under delegation. The niche firm therefore requires greater agent accuracy, and the associated reduction in price sensitivity, before it is willing to grant access under delegation mode.

The firm whose willingness to participate determines bilateral access is also different under the two modes. Under assistance mode, only niche access introduces new comparison shoppers, so the niche firm's threshold determines when both firms grant access. Under delegation mode, either firm's decision to join an accessible rival restores comparison among adopters, and the incumbent's larger direct business makes it the more reluctant participant. Its threshold therefore determines bilateral access. Regions II and III of Figure~\ref{fig:access-comparison} show the resulting difference: assistance mode sustains access from both firms, while delegation mode sustains access from only one.

\begin{corollary}[Consumer Agent Adoption and Firm Access]\label{res:C1}

All three access thresholds strictly increase with the share $s$ of consumers using the agent. Greater consumer adoption of the agent therefore requires greater agent accuracy to sustain bilateral access in either mode.
\end{corollary}

Greater consumer adoption expands the audience a firm can reach through the agent, but it also increases the competitive consequences of granting access. Under assistance mode, niche access turns more of the incumbent's captive customers into comparison shoppers. Although the niche firm gains sales, the additional competition reduces margins across its customer base. Under delegation mode, greater consumer adoption enlarges the accessible rival's captive market when a firm withholds access. This strengthens the pricing protection available to the excluded firm, while joining would restore competition over a larger group of consumers. In both modes, the larger potential audience does not by itself make bilateral access more attractive: a greater agent accuracy improvement is required to offset the competition that access creates. Thus, at a given agent accuracy, greater consumer adoption can cause a seller to withhold access and eliminate a bilateral-access equilibrium.

\subsection{Consumer Welfare and Agent Accuracy Design}
\label{subsec:consumer-welfare-design}

Product discovery and better fit information can improve consumers' choices, but firms' access and pricing responses determine whether these benefits translate into higher consumer surplus. In this subsection, we first compare consumer welfare with the no-LLM benchmark and across modes, and then examine what agent accuracy maximizes consumer surplus. In the no-LLM benchmark, all consumers shop directly with baseline product awareness and assessment accuracy $\eta_0$; we denote consumer surplus in this case by $CS_0$.

\begin{lemma}[Equilibrium Consumer Surplus]\label{lem:consumer-surplus-main}
In the interior, fully covered region, equilibrium consumer surplus for a given mode and access profile is
\begin{equation}
CS=v
-\underbrace{\left[\frac t2-\frac t4\sum_g m_g\eta_g
+\frac{t\eta_0\delta^2}{9b}\right]}_{\text{expected mismatch cost}}
-\underbrace{\frac{t\eta_0(9+\delta^2)}{9b}}_{\text{total payments}}.
\label{eq:consumer-welfare-decomposition}
\end{equation}
The sum runs over groups comparing both products; $m_g$ and $\eta_g$ are their masses and assessment accuracies. The captive-demand imbalance $\delta$ and comparison-demand price sensitivity measure $b$ are defined in Lemma~\ref{lem:pricing-main}.
\end{lemma}

Lemma~\ref{lem:consumer-surplus-main} separates consumer welfare into expected mismatch cost and total payments. Product discovery and better fit information can reduce the first cost by helping consumers purchase a product better suited to their needs. In the matching term $\frac{t}{4}\sum_g m_g\eta_g$, discovery increases the mass of consumers comparing both products, while better fit information improves their assessment accuracy. 

Equilibrium prices also affect expected mismatch cost: a price difference can induce consumers to buy the cheaper product even when the other product better fits their needs. This accounts for the additional mismatch cost $t\eta_0\delta^2/(9b)$. When $\delta=0$, Lemma~\ref{lem:pricing-main} implies equal equilibrium prices, so this additional mismatch cost disappears. Prices separately determine total payments, which equal total firm profit because marginal costs are zero. The pricing mechanisms in Section~\ref{subsec:access-comparison} therefore matter for both welfare components. Better information can improve matching while supporting higher prices, and captive customers can protect firms' margins even when they limit consumers' choices. Whether consumers gain depends on how the resulting changes in expected mismatch cost and total payments combine. Appendix~\ref{app:master-derivations} gives the derivation.

\begin{theorem}[Consumer Welfare Relative to No-LLM Benchmark]\label{res:T1}
(i) Assistance mode. Incumbent-only access weakly lowers consumer surplus. Bilateral access can benefit or harm consumers.

(ii) Delegation mode. Both one-sided equilibria strictly lower consumer surplus. Bilateral access gives the same consumer surplus as assistance mode at identical parameters.
\end{theorem}

The consumer welfare comparisons are summarized in Table~\ref{tab:access-consumer-welfare}. Under assistance mode, incumbent-only access improves fit information without expanding product awareness. Adopters who already know both products can use the agent to choose a better match, reducing expected mismatch cost in Lemma~\ref{lem:consumer-surplus-main}. However, better fit information also makes these consumers less sensitive to price, allowing both firms to charge more. The matching gains accrue only to adopters who compare both products, whereas the higher prices apply to all consumers, including non-adopters and captive customers. Throughout this equilibrium region, the increase in total payments exceeds the reduction in expected mismatch cost. Consumers therefore lose despite receiving useful information.\footnote{The loss is strict for $\kappa>1$. At $\kappa=1$, fit information and awareness remain unchanged, reproducing no-LLM consumer surplus.}

\begin{table}[htbp]
\centering
\caption{Equilibrium Access and Consumer Welfare Relative to the No-LLM Benchmark}
\label{tab:access-consumer-welfare}
\begingroup
\singlespacing
\renewcommand{\arraystretch}{1.2}
\begin{tabular}{lcc}
\toprule
Equilibrium access & Assistance mode & Delegation mode \\
\midrule
Both firms & Gain or loss & Gain or loss \\
Incumbent only & Loss$^{*}$ & Loss \\
Niche only & No equilibrium & Loss \\
\bottomrule
\end{tabular}
\endgroup
\par\smallskip
\begin{minipage}{0.63\textwidth}
\footnotesize
\textit{Note:} $^{*}$Neutral at $\kappa=1$, when no fit information is added.
\end{minipage}
\end{table}

Bilateral access adds discovery to the improvement in fit information. Previously unaware users of the agent can now compare the niche product with the incumbent, creating new opportunities for better matches. Both firms must now compete for these purchases. The incumbent has fewer captive customers on whom to preserve a high margin, so it competes more aggressively; the niche firm consequently loses some of the pricing protection supplied by its rival's captive demand. At the assistance mode access threshold, these changes both reduce expected mismatch cost and lower total payments relative to the no-LLM benchmark. Consumer welfare therefore rises. At higher accuracies, however, more precise fit information softens price competition further. Matching continues to improve, but the associated increase in payments can leave consumers worse off than without the agent. Appendix~\ref{app:benchmark} gives the no-LLM benchmark outcomes and Appendix~\ref{app:outcomes} gives the exact comparisons.

Under one-sided access in delegation mode, adopters must purchase from the accessible seller. Better fit information cannot help them select between products, so they contribute no product-comparison benefit to the matching term in Lemma~\ref{lem:consumer-surplus-main}. Niche-only access makes adopters aware of the niche product, but awareness alone does not improve their average match when they must buy that product regardless of fit. Meanwhile, captive delegated purchases discourage the accessible firm from cutting its price: a price cut would also reduce revenue from consumers who cannot switch sellers. Its higher price allows the excluded firm to charge more to direct customers. Total payments consequently rise, and consumer surplus remains below the no-LLM benchmark under either one-sided equilibrium.

\begin{proposition}[Consumer Welfare across Modes]\label{res:P3}
At identical parameters, assistance mode gives weakly higher consumer surplus than every delegation mode equilibrium, with equality exactly when both modes sustain bilateral access.
\end{proposition}

In regions II and III of Figure~\ref{fig:access-comparison}, assistance mode sustains bilateral access, so adopters can discover the niche product and use improved fit information to compare both sellers. Delegation mode instead restricts adopters to one seller, removing their ability to use this information to select a better match. This reduces the direct matching benefit identified in Lemma~\ref{lem:consumer-surplus-main}. Captive delegated purchases also weaken the accessible seller's incentive to compete on price and allow its rival to maintain higher margins on direct sales. These pricing responses raise total payments under delegation mode. The combination of lost comparison opportunities and higher payments makes consumers worse off.

In region I, assistance mode has incumbent-only access, while either seller alone can grant access under delegation mode. When the incumbent alone grants access under both modes, assistance mode still allows adopters who know the niche product to compare and purchase it. This preserves matching opportunities and price competition that delegation mode removes. If the niche firm alone grants access under delegation mode, its discovery does not restore comparison because adopters cannot purchase the incumbent. A smaller equilibrium price difference can partly offset this loss by reducing purchases driven by price rather than fit among non-adopters. This reduces the additional mismatch cost identified in Lemma~\ref{lem:consumer-surplus-main}. Nevertheless, these possible benefits are insufficient to offset higher total payments and the loss of comparison among adopters. Assistance mode therefore yields greater consumer surplus under either delegation mode equilibrium.

In region IV, both firms grant access under both modes. Consumers receive the same information and purchase options, and firms face the same demand conditions. Both expected mismatch cost and total payments in Lemma~\ref{lem:consumer-surplus-main} therefore coincide, giving identical consumer welfare.

Next, we examine what agent accuracy maximizes consumer welfare, holding $s,\alpha,\eta_0,t,v$ fixed and allowing firms to adjust access. Under delegation mode, when two access equilibria can exist at the same accuracy level, we use the lower of their consumer-surplus values, denoted $\underline{CS}^{d}$, so that our conclusions are robust to equilibrium selection.

\begin{theorem}[Consumer-Optimal Agent Accuracy]\label{res:T2}

Under either mode, the least accurate agent sustaining bilateral access maximizes consumer surplus when baseline fit accuracy is sufficiently high yet a more accurate agent remains feasible. Specifically, this holds when
\[
\widehat\eta_{CS}^{m}(s,\alpha)<\eta_0<\frac{1}{k_m^2},
\]
where $k_{a}=\underline\kappa^{a}$ and $k_{d}=\underline\kappa_B^{d}$ are the bilateral-access thresholds. When $\eta_0>\frac{1}{k_m^2}$, no feasible level of agent accuracy can sustain bilateral access under mode $m$. At $\eta_0=\frac{1}{k_m^2}$, the bilateral-access threshold equals the maximum feasible accuracy and maximizes consumer surplus. When $\eta_0\le\widehat\eta_{CS}^{m}(s,\alpha)$, the most accurate feasible agent, $\kappa=1/\sqrt{\eta_0}$, maximizes consumer surplus.
\end{theorem}

Appendix~\ref{app:outcomes} gives the baseline accuracy cutoffs $\widehat\eta_{CS}^{m}(s,\alpha)$ and the full characterization of consumer-optimal agent accuracy. Above each bilateral access threshold, both products remain accessible, so increasing agent accuracy improves consumers' choices without expanding their purchase options. Expected mismatch cost falls, but the sharper distinction between products also makes comparison shoppers less sensitive to price. Firms respond by raising prices, increasing total payments. Theorem~\ref{res:T2} identifies cases in which this payment increase outweighs the matching improvement. When baseline fit accuracy $\eta_0$ is already relatively high and bilateral access remains feasible, assessments at the access threshold are closer to perfect fit information. Moving to the most accurate feasible agent then offers less remaining scope for matching gains, allowing the lower payments at the threshold to be more valuable to consumers.

Reducing agent accuracy just below the threshold changes firms' access decisions. Under assistance mode, the niche firm withholds access, and previously unaware adopters lose the opportunity to compare its product with the incumbent. Under delegation mode, the incumbent withholds access, leaving all adopters captive to the niche firm. In both cases, losing comparison opportunities also weakens the pricing pressure that access creates, and consumer surplus falls discretely. The access threshold can therefore be optimal because it retains both products while limiting the total payments associated with more accurate information.

\begin{figure}[h!]
\centering
\includegraphics[width=0.9\textwidth]{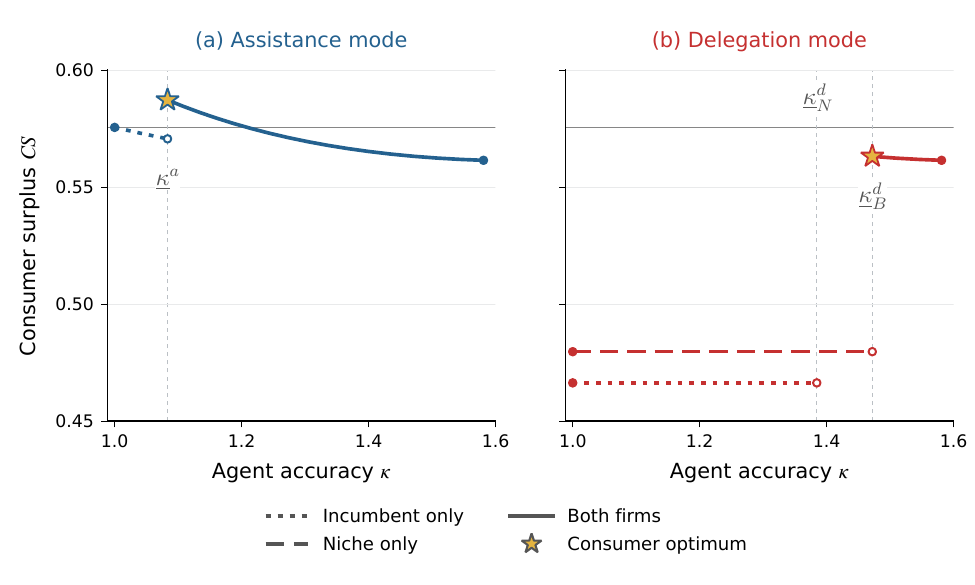}
\caption{Consumer Welfare and Optimal Agent Accuracy}
\label{fig:consumer-welfare-accuracy}
\begin{minipage}{\textwidth}
\footnotesize
\textit{Note:} Curves show consumer surplus $CS$, with $\alpha=.8$, $s=.15$, $\eta_0=.4$, $t=1$, and $v=1.5$. The horizontal gray line marks the no-LLM benchmark $CS_0$. Stars mark consumer-optimal accuracies.
\end{minipage}
\end{figure}

Figure~\ref{fig:consumer-welfare-accuracy} illustrates an example in which the most accurate feasible agent does not maximize consumer welfare. Consumer surplus jumps upward when each mode achieves bilateral access, then declines as agent accuracy increases further. The stars mark the consumer-optimal access thresholds, both below the maximum feasible agent accuracy. The flat segments under delegation mode also show that different agent accuracy levels can yield the same consumer surplus: while one-sided access remains unchanged, better fit information affects neither purchases nor prices.

\begin{corollary}[Optimal Consumer Welfare and Agent Accuracy across Modes]\label{res:C2}
At identical parameters, the consumer-optimal agent is weakly more accurate under delegation mode, yet delivers weakly lower consumer welfare than under assistance mode. The optimal accuracies satisfy
\[
\kappa_{CS}^{d}\geq\kappa_{CS}^{a}.\footnote{Delegation-mode welfare is evaluated using $\underline{CS}^{d}$. If several accuracies deliver the same maximum consumer surplus, we use the highest accuracy when comparing the two modes.}
\]
\end{corollary}

The welfare comparison follows from Proposition~\ref{res:P3}. At any agent accuracy chosen under delegation mode, assistance mode delivers at least as much consumer surplus by preserving product comparison and limiting the payments supported by captive delegated purchases. Choosing its own optimal agent accuracy can only improve on that value. Thus allowing each mode to choose agent accuracy separately preserves assistance mode's welfare advantage, even though the two modes need not choose the same accuracy.

The agent accuracy comparison reflects the different requirements for bilateral access. When both modes select their access thresholds, delegation mode needs more accurate fit information to make firms willing to compete for adopters, as established in Proposition~\ref{res:P1}. That greater agent accuracy reduces expected mismatch cost relative to the assistance mode threshold, but it also supports higher total payments. In these cases, the matching improvement is smaller than the additional payments, so the more accurate agent under delegation mode delivers less consumer welfare. 

\begin{corollary}[Consumer Adoption of the Agent and Consumer Welfare]\label{res:C3}
Holding agent accuracy and other market parameters fixed, greater consumer adoption of the LLM shopping agent can strictly reduce consumer surplus under either mode.
\end{corollary}

Consumer adoption of the agent affects both welfare components in Lemma~\ref{lem:consumer-surplus-main}, even while firms' access decisions remain unchanged. With bilateral access, greater consumer use brings more shoppers into product comparison and gives them better fit information. Discovery also reduces the incumbent's captive customer base, encouraging price competition. When the accuracy improvement is modest, these matching and pricing effects benefit consumers. With highly accurate assessments, however, more shoppers enter a segment that is relatively insensitive to price. The resulting increase in total payments can outweigh the benefits of wider comparison and better matching.

With incumbent-only access under assistance mode, greater consumer use spreads the improvement in fit information without creating additional awareness of the niche product. When the agent improves assessments, expected mismatch cost falls, but the increase in total payments dominates. Under one-sided access in delegation mode, greater consumer use instead moves more shoppers into captive purchases. Adopters who would otherwise compare products lose that option, while the accessible seller has a larger customer base on which to protect its margin. The resulting pricing protection also allows the excluded seller to charge more. These effects raise total payments and reduce consumer surplus even before firms change access.

Corollary~\ref{res:C1} identifies a further effect through firms' access decisions. Greater consumer adoption of the agent raises the agent accuracy required to sustain bilateral access. At a fixed agent accuracy, a seller may therefore withhold access, removing comparison opportunities and causing a discrete consumer-surplus loss. Since gains relative to the no-LLM benchmark require bilateral access, greater consumer use can require a more accurate agent to benefit consumers. Appendix~\ref{app:outcomes} provides the derivations.

\FloatBarrier
\subsection{Firm Profits and Agent Accuracy Design}
\label{subsec:firm-profits-design}
Consumers and firms could prefer different agent designs. This subsection establishes the firm side of that contrast. Higher consumer payments increase total firm profit, but the gains need not be shared by both firms. We first compare individual firm profits with the no-LLM benchmark, then examine which agent accuracy maximizes total firm profit.

\begin{lemma}[Equilibrium Firm Profits]\label{lem:firm-profits-main}
In the interior, fully covered region, equilibrium profits for a given mode and access profile are
\begin{equation}
\pi_B^*=\frac{t\eta_0(3+\delta)^2}{18b},\qquad
\pi_N^*=\frac{t\eta_0(3-\delta)^2}{18b}.
\label{eq:individual-profits-main}
\end{equation}
Here the captive-demand imbalance $\delta$ and comparison-demand price sensitivity measure $b$ are defined in Lemma~\ref{lem:pricing-main}. Total firm profit is $\Pi=\pi_B^*+\pi_N^*=t\eta_0(9+\delta^2)/(9b)$, equal to the payments in Lemma~\ref{lem:consumer-surplus-main}.
\end{lemma}

Lemma~\ref{lem:firm-profits-main} connects profits to the demand conditions established in Section~\ref{subsec:access-comparison}. Lower comparison-demand price sensitivity, measured by $b$, raises both firms' prices and profits. Meanwhile, changes in exposure shift captive demand between firms $\delta$, which affects the distribution of sales and profits. A firm's profit therefore depends on how its margin and customer base change together. Appendix~\ref{app:master-derivations} gives the derivation.

\begin{proposition}[Firm Profits Relative to No-LLM Benchmark]\label{res:P4}
Under assistance mode, the incumbent earns less than in the no-LLM benchmark when
\[
\underline\kappa^{a}\leq\kappa<\widehat\kappa_{B0}(s,\alpha),
\qquad \kappa\in\mathcal K(\eta_0),
\]
where the access threshold $\underline\kappa^{a}$ is defined in Proposition~\ref{res:P1}. The niche firm's profit is weakly higher than its no-LLM benchmark under assistance mode, while both firms earn strictly more under delegation mode in every equilibrium.
\end{proposition}

Appendix~\ref{app:distribution} derives the LLM agent accuracy cutoff $\widehat\kappa_{B0}(s,\alpha)$ and full details on the comparison. Under assistance mode, the incumbent's access decision and its gain relative to the no-LLM benchmark involve different comparisons. Holding the niche firm's decision fixed, incumbent access improves fit information and supports higher margins. Relative to the no-LLM benchmark, however, niche access turns previously captive incumbent customers into comparison shoppers. The incumbent loses sales and faces stronger price competition, which can outweigh its benefit from better information. Withholding its own access would not reverse discovery; it would only sacrifice the additional fit information. Voluntarily granting access is therefore consistent with a potential loss relative to the no-LLM benchmark. The cutoff $\widehat\kappa_{B0}$ marks the agent accuracy at which the margin gains from better fit information restore its no-LLM profit under bilateral access.

The niche firm is weakly better off than in the no-LLM benchmark. When it withholds access, the incumbent's access improves assessments and supports higher prices without changing either firm's aggregate sales. When the niche firm grants access, it earns at least as much as it would by withholding access. Its equilibrium access decision thus preserves a gain relative to its no-LLM profit. 

Under delegation mode, one-sided access creates captive purchases that support higher margins for both sellers. The accessible firm has less incentive to cut its price because doing so would also reduce revenue from captive adopters. Its higher price allows the excluded seller to charge more to the direct customers it retains. Although that seller loses purchases, its margin increase more than compensates. Bilateral access is an equilibrium only when each firm earns at least as much by granting access as by withholding it while its rival grants access. Since withholding already gives a profit above the no-LLM benchmark, both firms also gain in bilateral equilibria.

Finally, we examine which agent accuracy maximizes total firm profit, $\Pi=\pi_B^*+\pi_N^*$, allowing firms to adjust access. This intuitively corresponds to the objective of the platform or agent provider, whose goal is to maximize commissions from the firms. Under delegation mode, we again use the lower total profit across access equilibria, $\underline\Pi^{d}$, so that the conclusions are robust to equilibrium selection.

\begin{theorem}[Agent Accuracy Maximizing Total Firm Profit]\label{res:T3}The most accurate feasible agent need not maximize total firm profit. Under either mode, a less accurate agent preserving one-sided access can yield strictly higher profit when
\[
\widehat\eta_{\Pi}^{m}(s,\alpha)<\eta_0\leq\frac{1}{k_m^2},
\]
where the access thresholds $k_m$ are defined in Theorem~\ref{res:T2}. When $\eta_0>\frac{1}{k_m^2}$, no feasible level of agent accuracy can sustain bilateral access under mode $m$. When $\eta_0\leq\widehat\eta_{\Pi}^{m}(s,\alpha)$, the most accurate feasible agent, $\kappa=1/\sqrt{\eta_0}$, maximizes total firm profit.

\end{theorem}

Appendix~\ref{app:profit-design} derives the baseline fit accuracy cutoff $\widehat\eta_{\Pi}^{m}(s,\alpha)$ and the full characterization of firm-optimal agent accuracy. One-sided access preserves captive customers and the higher prices they support. The condition in Theorem~\ref{res:T3} identifies when the additional margins from better fit information cannot compensate for the loss of this pricing protection under bilateral access, even at maximum feasible agent accuracy. A higher baseline fit accuracy leaves less room for further accuracy improvements after both firms grant access, making that loss harder to recover.

\begin{figure}[h!]
\centering
\includegraphics[width=\textwidth]{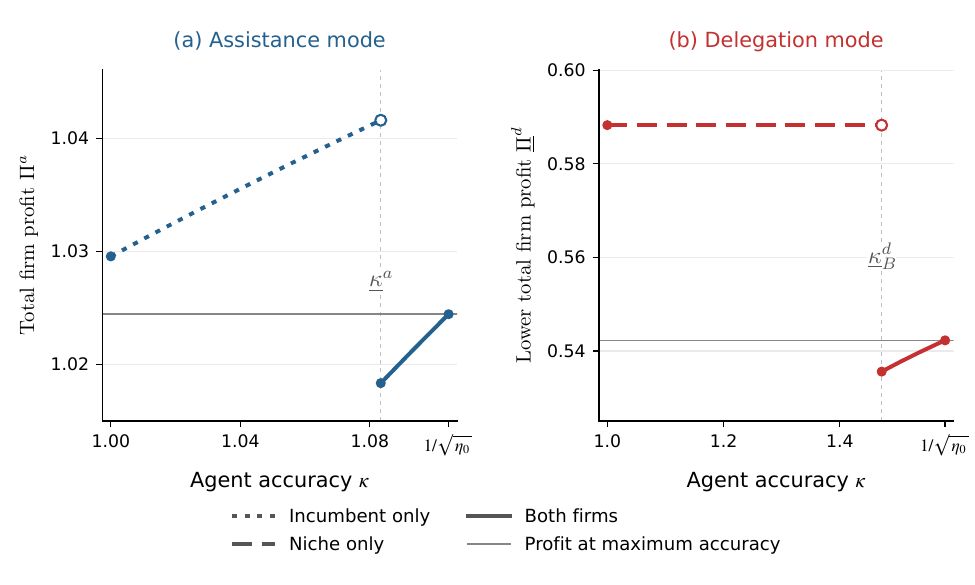}
\caption{Agent Accuracy and Total Firm Profit}
\label{fig:total-profit-accuracy}
\begin{minipage}{\textwidth}
\footnotesize
\textit{Note:} Panel (a) shows total firm profit under assistance mode; panel (b) shows the lower total profit across access equilibria under delegation mode. Both panels use $\alpha=.8$, $s=.15$, and $t=1$. Panel (a) has $\eta_0=.82$ and $v=2.55$; panel (b) has $\eta_0=.4$ and $v=1.5$. Thin gray lines show profit at maximum feasible agent accuracy, $1/\sqrt{\eta_0}$.
\end{minipage}
\end{figure}

Under assistance mode, keeping the niche firm out leaves previously unaware adopters captive to the incumbent. These customers support a higher incumbent price, allowing the niche firm to charge more as well. Niche access turns them into comparison shoppers and reduces total profit. Under the theorem's condition, retaining this pricing protection at accuracies just below $\underline\kappa^{a}$ is more profitable than offering the most accurate feasible agent with both sellers accessible.

Under delegation mode, one-sided access makes all delegated purchases captive to the accessible seller. Bilateral access restores comparison among adopters and weakens the pricing protection for both firms. Under the theorem's condition, even niche-only access (the less profitable of the two one-sided outcomes) yields higher total profit than bilateral access at maximum feasible accuracy. Since agent accuracy does not change purchases or prices within either one-sided outcome, this profit advantage persists throughout the range retaining one-sided access.

Figure~\ref{fig:total-profit-accuracy} illustrates the cases when lower agent accuracy can generate higher total profit in both modes. Under assistance mode in panel (a), profit rises as accuracy approaches the access threshold but falls when the niche firm grants access. Accuracies just below that threshold therefore outperform maximum feasible agent accuracy. Under delegation mode in panel (b), the entire one-sided range maximizes the lower total profit across access equilibria. Its flat profit exceeds what both firms earn together under bilateral access at maximum feasible agent accuracy.

\FloatBarrier
\section{Discussion}\label{sec:conclusion}

LLM shopping agents can help consumers in discovering products and identifying products that better suit their needs. Our analysis shows, however, that these potential benefits need not translate into higher consumer surplus or firm profits when firms strategically decide prices and access to these agents. Comparing assistance mode and delegation mode with the market without an LLM shopping agent, we show that the consequences depend on how agents reshape competition. Product discovery creates comparison opportunities, while more precise fit information and captive demand can support higher prices. Consequently, consumers can be worse off than without an LLM shopping agent under either mode. These findings have important implications for policies governing agent design and seller access as LLM shopping agents become more accurate, take on greater purchasing authority, and are adopted by more consumers.

\subsection{Policy Implications}

Our findings closely relate to recent policy discussions on the security and accountability of transactions delegated to LLM agents, including discussions on interoperability and retailers' decisions to admit outside agents \citep{waller2026AIAgentPayments}. In parallel, EU policy establishes transparency requirements for interactions with AI systems \citep{ec2026AITransparency} and promotes rival access to specified platform functionality and search data \citep{ec2026GoogleAIAccess}. Our analysis complements these initiatives by showing how sellers' access and pricing responses determine whether LLM agents benefit consumers. Even an agent acting in consumers' interests can reduce consumer surplus through these market responses. As shopping agents become more capable and widely used, consumer protection should therefore address their effects on competition alongside the security and reliability of individual transactions.

First, policies should address agent design and sellers' strategic access decisions jointly. Under assistance mode, access restrictions can prevent product discovery, although consumers remain free to purchase products they already know. Under delegation mode, these restrictions also limit purchasing options, creating captive purchases that protect margins and make bilateral access harder to sustain. Policies promoting shopping agents should therefore preserve opportunities for comparison alongside improvements in agent capabilities. Such policies should consider both widely known and less-known sellers, because the seller limiting bilateral access may change from the niche firm to the incumbent under different market conditions. Focusing only on access restrictions by widely known sellers would miss a source of limited comparison.

Second, policies governing agent accuracy should account for purchasing authority and consumers' baseline fit information. An accuracy level sufficient to retain both sellers under assistance mode may be insufficient under delegation mode. Moreover, when baseline fit information is sufficiently accurate and bilateral access remains feasible, accuracy just sufficient to retain both sellers can maximize consumer surplus by limiting price increases. When baseline information is poor, greater matching gains can instead make maximum feasible accuracy optimal. Accuracy assessments should therefore consider seller coverage and pricing responses alongside matching performance, with attention to differences across modes and product categories.

In addition, access and accuracy policies should adapt as consumer adoption of the agent expands. Greater consumer use raises the accuracy required to retain both sellers, so an agent that initially sustains bilateral access can lose a seller even if its capabilities remain unchanged.  Updating accuracy may help preserve bilateral access as consumer use grows, but the appropriate adjustment should also account for its effects on matching and payments. Consumer protection thus requires attention to how the benefits of agent use change as it becomes more widespread.

Finally, policies should account for potential conflicts between commercial incentives and consumer welfare. Accuracy designs that increase total firm profit need not maximize consumer surplus, so commercial returns alone cannot establish whether an agent benefits consumers. These assessments should also extend beyond agent users. Because firms charge uniform prices, the higher margins supported by captive delegated purchases can raise prices for non-adopters as well. Consumer protection consequently requires a market-wide perspective rather than relying solely on outcomes among consumers who transact through the agent.

\subsection{Limitations and Future Research}

Our model has several limitations. First, we treat consumer use of the agent and the mode as exogenous, focus only on two firms, and abstract from platform pricing and ranking design. Our welfare measure also excludes automation's time and effort savings, which may influence consumers' willingness to delegate purchases. Besides, we abstract from financial arrangements between firms and agent developers, such as commissions. These arrangements could change sellers' returns from granting access and developers' incentives over agent design. Finally, the analysis concerns an interior, fully covered competitive market. When category value or consumer use moves the market outside this region, prices can become anchored by consumers' reservation values rather than by competition. Such markets fall outside our focus on how agents reshape competition.\footnote{Accordingly, our results are most relevant to must-have categories in which consumers continue to purchase and firms compete for comparison shoppers. In discretionary categories, by contrast, the outside option can discipline prices and alter the agent's welfare effects. At lower category values, consumers' ability to forgo purchases limits the prices supported by captive demand. We expect this price discipline to weaken the pricing protection that motivates access restrictions. At higher category values, serving captive consumers at high prices becomes more attractive, so we expect the pricing protection and access restrictions behind the consumer-welfare losses we identify to persist or strengthen.}

There are several directions for future research. First, we focus on firms' access decisions toward an exogenous shopping agent independent of the firms. We do not model firms that also develop and operate their own shopping agents, such as Amazon \citep{mehtaChilimbi2024Rufus}. Our model therefore does not explain firms' decisions to develop internal agents or how agent ownership affects their treatment of third-party agents. Future research can examine such platform decisions about developing an internal shopping agent or granting access to third-party agents. Another extension would introduce contracts between sellers and agent developers, examining how commissions influence seller access, agent design, and prices. Further research could also endogenize consumer use of agents and mode choice, incorporating both the convenience benefits of automation and the prices and product coverage consumers expect to encounter. Richer assortments with heterogeneous sellers would help assess how the access incentives identified here extend beyond a duopoly.

\section*{Funding and Competing Interests}
All authors certify that they have no affiliations with or involvement in any organization or entity with any financial interest or non-financial interest in the subject matter or materials discussed in this manuscript. The authors have no funding to report.

\onehalfspacing
\setlength\bibsep{0pt}
\bibliographystyle{ormsv080}
\bibliography{references.bib}

@article{andersonRenault2006,
  author = {Anderson, Simon P. and Renault, R{\'e}gis},
  title = {Advertising Content},
  journal = {American Economic Review},
  year = {2006},
  volume = {96},
  number = {1},
  pages = {93--113},
}

@article{armstrongVickersZhou2009,
  author = {Armstrong, Mark and Vickers, John and Zhou, Jidong},
  title = {Prominence and Consumer Search},
  journal = {RAND Journal of Economics},
  year = {2009},
  volume = {40},
  number = {2},
  pages = {209--233},
}

@article{anandShachar2009,
  author = {Anand, Bharat N. and Shachar, Ron},
  title = {Targeted Advertising as a Signal},
  journal = {Quantitative Marketing and Economics},
  year = {2009},
  volume = {7},
  number = {3},
  pages = {237--266},
}

@article{brynjolfssonHuSmith2006,
  author = {Brynjolfsson, Erik and Hu, Yu Jeffrey and Smith, Michael D.},
  title = {From Niches to Riches: Anatomy of the Long Tail},
  journal = {Sloan Management Review},
  year = {2006},
  volume = {47},
  number = {4},
  pages = {67--71}
}

@article{guXie2013,
  author = {Gu, Zheyin (Jane) and Xie, Ying},
  title = {Facilitating Fit Revelation in the Competitive Market},
  journal = {Management Science},
  year = {2013},
  volume = {59},
  number = {5},
  pages = {1196--1212},
}

@article{iyerPazgal2003,
  author = {Iyer, Ganesh and Pazgal, Amit},
  title = {Internet Shopping Agents: Virtual Co-Location and Competition},
  journal = {Marketing Science},
  year = {2003},
  volume = {22},
  number = {1},
  pages = {85--106},
}

@article{iyerSobermanVillasBoas2005,
  author = {Iyer, Ganesh and Soberman, David and Villas-Boas, J. Miguel},
  title = {The Targeting of Advertising},
  journal = {Marketing Science},
  year = {2005},
  volume = {24},
  number = {3},
  pages = {461--476},
}

@article{lewisSappington1994,
  author = {Lewis, Tracy R. and Sappington, David E. M.},
  title = {Supplying Information to Facilitate Price Discrimination},
  journal = {International Economic Review},
  year = {1994},
  volume = {35},
  number = {2},
  pages = {309--327},
}

@misc{yanEtAl2026ShoppingAssistant,
  author = {Yan, Se and Zhong, Han and Zhong, Zemin and Zhou, Wenyu},
  title = {Shopping with a Platform {AI} Assistant: Who Adopts, When in the Journey, and What For},
  year = {2026},
  eprint = {2603.24947},
  archivePrefix = {arXiv},
  primaryClass = {cs.AI},
  url = {https://arxiv.org/abs/2603.24947}
}

@misc{verge2024PerplexityBuy,
  author = {David, Emilia},
  title = {{Perplexity}'s {AI} Search Engine Can Now Buy Products For You},
  year = {2024},
  url = {https://www.theverge.com/2024/11/18/24300186/perplexity-shopping-buy-with-pro-ai-search},
  note = {Accessed June 11, 2026}
}

@article{bick2026rapid,
  title={The rapid adoption of generative {AI}},
  author={Bick, Alexander and Blandin, Adam and Deming, David J},
  journal={Management Science},
  year={2026},
  publisher={INFORMS},
  volume={72},
  number={10},
  pages={8440--8456}
}

@article{goeree2008limited,
  title={Limited information and advertising in the {US} personal computer industry},
  author={Goeree, Michelle Sovinsky},
  journal={Econometrica},
  volume={76},
  number={5},
  pages={1017--1074},
  year={2008},
  publisher={Wiley Online Library}
}

@article{honka2017advertising,
  title={Advertising, consumer awareness, and choice: {E}vidence from the {US} banking industry},
  author={Honka, Elisabeth and Horta{\c{c}}su, Ali and Vitorino, Maria Ana},
  journal={The RAND Journal of Economics},
  volume={48},
  number={3},
  pages={611--646},
  year={2017},
  publisher={Wiley Online Library}
}

@misc{reuters2025aishopping,
  author       = {McLymore, Arriana},
  title        = {As {AI} Reshapes Shopping, {U.S.} Retailers Try to Change How They Are Seen Online},
  year         = {2025},
  howpublished = {Reuters},
  url          = {https://www.reuters.com/business/media-telecom/ai-reshapes-shopping-us-retailers-try-change-how-theyre-seen-online-2025-11-26/},
  note         = {Accessed August 10, 2026}
}

@article{dimoka2012product,
  title={On product uncertainty in online markets: {T}heory and evidence},
  author={Dimoka, Angelika and Hong, Yili and Pavlou, Paul A},
  journal={MIS Quarterly},
  volume={36},
  number={2},
  pages={395--426},
  year={2012},
}

@article{hong2014product,
  title={Product fit uncertainty in online markets: {N}ature, effects, and antecedents},
  author={Hong, Yili and Pavlou, Paul A},
  journal={Information Systems Research},
  volume={25},
  number={2},
  pages={328--344},
  year={2014},
  publisher={INFORMS}
}

@article{haubl2000consumer,
  title={Consumer decision making in online shopping environments: {T}he effects of interactive decision aids},
  author={H{\"a}ubl, Gerald and Trifts, Valerie},
  journal={Marketing Science},
  volume={19},
  number={1},
  pages={4--21},
  year={2000},
  publisher={INFORMS}
}

@article{wan2024product,
  title={How do product recommendations help consumers search? {E}vidence from a field experiment},
  author={Wan, Xiang and Kumar, Anuj and Li, Xitong},
  journal={Management Science},
  volume={70},
  number={9},
  pages={5776--5794},
  year={2024},
  publisher={INFORMS}
}

@misc{openAI2025InstantCheckout,
  author       = {{OpenAI}},
  title        = {Buy it in {ChatGPT}: {I}nstant Checkout and the Agentic Commerce Protocol},
  year         = {2025},
  url = {https://openai.com/index/buy-it-in-chatgpt/},
  note         = {Accessed August 23, 2026}
}

@article{li2018recommender,
  author  = {Li, Lusi and Chen, Jianqing and Raghunathan, Srinivasan},
  title   = {Recommender System Rethink: Implications for an Electronic Marketplace with Competing Manufacturers},
  journal = {Information Systems Research},
  year    = {2018},
  volume  = {29},
  number  = {4},
  pages   = {1003--1023},
  disabled_doi    = {10.1287/isre.2017.0765}
}

@article{zhou2023competing,
  author  = {Zhou, Bo and Zou, Tianxin},
  title   = {Competing for Recommendations: The Strategic Impact of Personalized Product Recommendations in Online Marketplaces},
  journal = {Marketing Science},
  year    = {2023},
  volume  = {42},
  number  = {2},
  pages   = {360--376},
}

@article{qiu2025personalization,
  author  = {Qiu, Liying and Huang, Yan and Singh, Param Vir and Srinivasan, Kannan},
  title   = {Personalization, Consumer Search, and Algorithmic Pricing},
  journal = {Marketing Science},
  year    = {2025},
  volume  = {44},
  number  = {6},
  pages   = {1278--1298},
}

@inproceedings{bergemannozmen2006,
  author    = {Bergemann, Dirk and {\"O}zmen, Deran},
  title     = {Optimal Pricing with Recommender Systems},
  booktitle = {Proceedings of the 7th ACM Conference on Electronic Commerce},
  year      = {2006},
  pages     = {43--51},
}

@unpublished{leietal2025,
  author = {Lei, Yanzhe and Jiang, Zhong-Zhong and Zhang, Dan and Zhang, Rui},
  title  = {Joint Optimization of Pricing and Personalized Recommendations in Online Retailing},
  year   = {2025},
  url   = {https://papers.ssrn.com/sol3/papers.cfm?abstract_id=4672673}
}

@article{peitzsobolev2026,
  author  = {Peitz, Martin and Sobolev, Anton},
  title   = {Inflated Recommendations},
  journal = {RAND Journal of Economics},
  year    = {2026},
  volume  = {57},
  number  = {2},
  pages   = {368--385},
}

@misc{adobe2025AIShopping,
  author       = {Pandya, Vivek},
  title        = {{Adobe Analytics}: Traffic to {U.S.} Retail Websites from Generative {AI} Sources Jumps 1,200 Percent},
  year         = {2025},
  howpublished = {Adobe Blog},
  url          = {https://blog.adobe.com/en/publish/2025/03/17/adobe-analytics-traffic-to-us-retail-websites-from-generative-ai-sources-jumps-1200-percent},
  note         = {Accessed August 10, 2026}
}

@inproceedings{greenwoodEtAl2025AlgorithmicDelegates,
title={Designing algorithmic delegates: {T}he role of indistinguishability in human-{AI} handoff},
  author={Greenwood, Sophie and Levy, Karen and Barocas, Solon and Heidari, Hoda and Kleinberg, Jon},
  booktitle={Proceedings of the 26th ACM Conference on Economics and Computation},
  pages={306--336},
  year={2025}

}

@misc{lucierEtAl2026AgenticMarkets,
  author        = {Lucier, Brendan and Immorlica, Nicole and Mobius, Markus and Slivkins, Aleksandrs and Goldstein, Daniel G. and Hofman, Jake M. and Jaffe, Sonia and Rothschild, David M.},
  title         = {Consumer Search and Social Learning in Agentic Markets},
  year          = {2026},
  eprint        = {2603.25893},
  archivePrefix = {arXiv},
  primaryClass  = {cs.GT},
  url           = {https://arxiv.org/abs/2603.25893},
}

@misc{google2025AgentPaymentsProtocol,
  author       = {Parikh, Stavan and Surapaneni, Rao},
  title        = {Powering {AI} Commerce with the New Agent Payments Protocol ({AP2})},
  year         = {2025},
  month        = sep,
  note         = {Accessed August 10, 2026},
  url          = {https://cloud.google.com/blog/products/ai-machine-learning/announcing-agents-to-payments-ap2-protocol}
}

@misc{smith2026AmazonBuyForMe,
  author       = {Smith, Allison},
  title        = {Brands Are Upset That {``Buy For Me''} Is Featuring
                  Their Products on {Amazon} Without Permission},
  year         = {2026},
  howpublished = {Modern Retail},
  note         = {Accessed August 10, 2026},
  url          = {https://www.modernretail.co/technology/brands-are-upset-that-buy-for-me-is-featuring-their-products-on-amazon-without-permission/}
}

@misc{reuters2025AmazonPerplexity,
  author       = {{Reuters}},
  title        = {{Amazon} Sues {Perplexity} over `Agentic' Shopping Tool},
  year         = {2025},
  howpublished = {Reuters},
  note         = {Accessed August 10, 2026},
  url          = {https://www.reuters.com/business/retail-consumer/perplexity-receives-legal-threat-amazon-over-agentic-ai-shopping-tool-2025-11-04/}
}

@misc{shopify2025ChatGPTCommerce,
  author       = {{Shopify}},
  title        = {{Shopify} and {OpenAI} Bring Commerce to {ChatGPT}},
  year         = {2025},
  howpublished = {Shopify News},
  note         = {Accessed August 10, 2026},
  url          = {https://www.shopify.com/news/shopify-open-ai-commerce}
}

@article{kaiser2026frontiers,
  author  = {Kaiser, Maximilian and Schulze, Christian},
  title   = {Frontiers: {ChatGPT} Referrals to E-Commerce Websites: How Do {LLMs} Compare Against Traditional Channels?},
  journal = {Marketing Science},
  year    = {2026},
  volume  = {45},
  number  = {4},
  pages   = {699--715}
}

@inproceedings{yao2022WebShop,
  author    = {Yao, Shunyu and Chen, Howard and Yang, John and Narasimhan, Karthik},
  title     = {{WebShop}: Towards Scalable Real-World Web Interaction with Grounded Language Agents},
  booktitle = {Advances in Neural Information Processing Systems},
  year      = {2022},
  volume    = {35},
  pages     = {20744--20757},
}

@misc{allouahEtAl2025AIShopping,
  author        = {Allouah, Amine and Besbes, Omar and Figueroa, Josu{\'e} D. and Kanoria, Yash and Kumar, Akshit},
  title         = {What Is Your {AI} Agent Buying? {E}valuation, Biases, Model Dependence, \& Emerging Implications for Agentic E-Commerce},
  year          = {2025},
  eprint        = {2508.02630},
  archivePrefix = {arXiv},
  primaryClass  = {cs.AI},
  url           = {https://arxiv.org/abs/2508.02630v3}
}

@misc{bansalEtAl2025MagenticMarketplace,
  author        = {Bansal, Gagan and Hua, Wenyue and Huang, Zezhou and Fourney, Adam and Swearngin, Amanda and Epperson, Will and Payne, Tyler and Hofman, Jake M. and Lucier, Brendan and Singh, Chinmay and Mobius, Markus and Nambi, Akshay and Yadav, Archana and Gao, Kevin and Rothschild, David M. and Slivkins, Aleksandrs and Goldstein, Daniel G. and Mozannar, Hussein and Immorlica, Nicole and Murad, Maya and Vogel, Matthew and Kambhampati, Subbarao and Horvitz, Eric and Amershi, Saleema},
  title         = {Magentic Marketplace: {A}n Open-Source Environment for Studying Agentic Markets},
  year          = {2025},
  eprint        = {2510.25779},
  archivePrefix = {arXiv},
  primaryClass  = {cs.MA},
  url           = {https://arxiv.org/abs/2510.25779}
}

@misc{caoHu2026SolicitThenSuggest,
  author        = {Cao, Shengyu and Hu, Ming},
  title         = {A Solicit-Then-Suggest Model of Agentic Purchasing},
  year          = {2026},
  eprint        = {2603.20972},
  archivePrefix = {arXiv},
  primaryClass  = {cs.GT},
  url           = {https://arxiv.org/abs/2603.20972}
}

@misc{fuHu2026StrategicBuyingAgents,
  author        = {Fu, Mingyang and Hu, Ming},
  title         = {Strategic Buying Agents},
  year          = {2026},
  eprint        = {2607.04708},
  archivePrefix = {arXiv},
  primaryClass  = {cs.AI},
  url           = {https://arxiv.org/abs/2607.04708}
}

@unpublished{calvanoEtAl2026AgenticCompetition,
  author = {Calvano, Emilio and Calzolari, Giacomo and Denicol{\`o}, Vincenzo and Pastorello, Sergio},
  title  = {Algorithms and Competition in Agentic Markets},
  year   = {2026},
  url    = {https://emiliocalvano.com/papers/algorithms-and-competition-in-agentic-markets.pdf}
}

@article{alonsoMatouschek2008OptimalDelegation,
  author  = {Alonso, Ricardo and Matouschek, Niko},
  title   = {Optimal Delegation},
  journal = {The Review of Economic Studies},
  year    = {2008},
  volume  = {75},
  number  = {1},
  pages   = {259--293},
}

@article{armstrongVickers2010DelegatedProjectChoice,
  author  = {Armstrong, Mark and Vickers, John},
  title   = {A Model of Delegated Project Choice},
  journal = {Econometrica},
  year    = {2010},
  volume  = {78},
  number  = {1},
  pages   = {213--244},
}

@inproceedings{kleinbergKleinberg2018DelegatedSearch,
  author    = {Kleinberg, Jon and Kleinberg, Robert},
  title     = {Delegated Search Approximates Efficient Search},
  booktitle = {Proceedings of the 2018 ACM Conference on Economics and Computation},
  year      = {2018},
  pages     = {287--302},
}

@article{zorcEtAl2025DelegatedSearch,
  author  = {Zorc, Sa{\v{s}}a and Tsetlin, Ilia and Hasija, Sameer and Chick, Stephen E.},
  title   = {The When and How of Delegated Search},
  journal = {Operations Research},
  year    = {2025},
  volume  = {73},
  number  = {1},
  pages   = {461--482}
}

@article{salz2022Intermediation,
  author  = {Salz, Tobias},
  title   = {Intermediation and Competition in Search Markets: An Empirical Case Study},
  journal = {Journal of Political Economy},
  year    = {2022},
  volume  = {130},
  number  = {2},
  pages   = {310--345}
}

@article{tehWright2022IntermediationSteering,
  author  = {Teh, Tat-How and Wright, Julian},
  title   = {Intermediation and Steering: Competition in Prices and Commissions},
  journal = {American Economic Journal: Microeconomics},
  year    = {2022},
  volume  = {14},
  number  = {2},
  pages   = {281--321}
}

@article{karleEtAl2020Segmentation,
  author  = {Karle, Heiko and Peitz, Martin and Reisinger, Markus},
  title   = {Segmentation versus Agglomeration: Competition between Platforms with Competitive Sellers},
  journal = {Journal of Political Economy},
  year    = {2020},
  volume  = {128},
  number  = {6},
  pages   = {2329--2374},
  disabled_doi    = {10.1086/705720}
}

@inproceedings{edenEtAl2024PlatformEquilibrium,
  author    = {Eden, Alon and Ma, Gary Qiurui and Parkes, David C.},
  title     = {Platform Equilibrium: Analyzing Social Welfare in Online Market Places},
  booktitle = {Proceedings of the 25th ACM Conference on Economics and Computation},
  year      = {2024},
  pages     = {542},
}

@article{roy2000StrategicSegmentation,
  author  = {Roy, Santanu},
  title   = {Strategic Segmentation of a Market},
  journal = {International Journal of Industrial Organization},
  year    = {2000},
  volume  = {18},
  number  = {8},
  pages   = {1279--1290},
}

@article{moorthyTehrani2023Targeting,
  author  = {Moorthy, Sridhar and Shahrokhi Tehrani, Shervin},
  title   = {Targeting Advertising Spending and Price on the {Hotelling} Line},
  journal = {Marketing Science},
  year    = {2023},
  volume  = {42},
  number  = {6},
  pages   = {1057--1079}
}

@misc{amazon2025BuyForMe,
  author       = {{Amazon}},
  title        = {{Amazon}'s New {`Buy for Me'} Feature Helps Customers Find and Buy Products from Other Brands' Sites},
  year         = {2025},
  howpublished = {About Amazon},
  url          = {https://www.aboutamazon.com/news/retail/amazon-shopping-app-buy-for-me-brands}
}

@article{johnsonMyatt2006,
  author = {Johnson, Justin P. and Myatt, David P.},
  title = {On the Simple Economics of Advertising, Marketing, and Product Design},
  journal = {American Economic Review},
  year = {2006},
  volume = {96},
  number = {3},
  pages = {756--784},
  disabled_doi= {10.1257/aer.96.3.756}
}

@misc{lobelMoreiraMouchtaki2025,
  author = {Lobel, Ilan and Moreira, Humberto and Mouchtaki, Omar},
  title = {Randomly Wrong Signals: {Bayesian} Auction Design with {ML} Predictions},
  year = {2025},
  url = {https://arxiv.org/abs/2502.08792}
}

@article{bayeMorgan2001,
  author = {Baye, Michael R. and Morgan, John},
  title = {Information Gatekeepers on the Internet and the Competitiveness of Homogeneous Product Markets},
  journal = {American Economic Review},
  year = {2001},
  volume = {91},
  number = {3},
  pages = {454--474},
  disabled_doi= {10.1257/aer.91.3.454}
}

@article{ronayne2021,
  author = {Ronayne, David},
  title = {Price Comparison Websites},
  journal = {International Economic Review},
  year = {2021},
  volume = {62},
  number = {3},
  pages = {1081--1110},
  disabled_doi = {10.1111/iere.12504}
}

@article{wangWright2020,
  author = {Wang, Chengsi and Wright, Julian},
  title = {Search Platforms: Showrooming and Price Parity Clauses},
  journal = {RAND Journal of Economics},
  year = {2020},
  volume = {51},
  number = {1},
  pages = {32--58},
  disabled_doi = {10.1111/1756-2171.12305}
}

@article{dukesLiu2016,
  author = {Dukes, Anthony and Liu, Lin},
  title = {Online Shopping Intermediaries: The Strategic Design of Search Environments},
  journal = {Management Science},
  year = {2016},
  volume = {62},
  number = {4},
  pages = {1064--1077},
  disabled_doi = {10.1287/mnsc.2015.2176}
}

@misc{ec2026GoogleAIAccess,
  author       = {{European Commission}},
  title        = {Commission Provides Guidance to {Google} for {AI} Interoperability on {Android} and Sharing of {Google Search} Data under the {Digital Markets Act}},
  year         = {2026},
  howpublished = {Digital Markets Act},
  url          = {https://digital-markets-act.ec.europa.eu/commission-provides-guidance-google-ai-interoperability-android-and-sharing-google-search-data-under-2026-07-16_en},
    note         = {Accessed November 12, 2026}
}

@misc{waller2026AIAgentPayments,
  author       = {Waller, Christopher J.},
  title        = {Payments in the Age of {AI} Agents},
  year         = {2026},
  howpublished = {Board of Governors of the Federal Reserve System},
  url          = {https://www.federalreserve.gov/newsevents/speech/waller20260928a.htm},
   note         = {Accessed November 12, 2026}
}

@misc{ec2026AITransparency,
  author       = {{European Commission}},
  title        = {Guidelines on Transparency Obligations for Providers and Deployers of Certain {AI} Systems},
  year         = {2026},
  howpublished = {Shaping Europe's Digital Future},
  note         = {Accessed August 6, 2026},
  url          = {https://digital-strategy.ec.europa.eu/en/policies/guidelines-ai-transparency-obligations}
}

@misc{walmart2026AgentShopping,
  author       = {{Walmart}},
  title        = {{Walmart} Makes It Possible for Agents to Shop
                  on Behalf of Customers, While Keeping
                  Customers in Control},
  year         = {2026},
  url={https://corporate.walmart.com/news/2026/10/Making-It-Possible-for-Agents-to-Shop-on-Behalf-of-Customers},
  note         = {Accessed November 12, 2026}
}

@misc{mehtaChilimbi2024Rufus,
  author       = {Mehta, Rajiv and Chilimbi, Trishul},
  title        = {{Amazon} Announces {Rufus}, a New Generative {AI}-Powered Conversational Shopping Experience},
  year         = {2024},
  howpublished = {About Amazon},
  note         = {Accessed November 12, 2026},
  url          = {https://www.aboutamazon.com/news/retail/amazon-rufus}
}

\clearpage
\setcounter{footnote}{0}

\setcounter{table}{0}
\renewcommand{\thetable}{EC.\arabic{table}}
\setcounter{figure}{0}
\renewcommand{\thefigure}{EC.\arabic{figure}}
\setcounter{equation}{0}
\renewcommand{\theequation}{EC.\arabic{equation}}
\pagenumbering{arabic}
\renewcommand*{\thepage}{ec\arabic{page}}
\appendix
\setcounter{lemma}{0}
\renewcommand{\thelemma}{EC.\arabic{lemma}}
\renewcommand{\theHlemma}{EC.\arabic{lemma}}

\begin{center}
   \Large{\textbf{Online Appendices}}
\end{center}
\section{The Competitive Region and the Pricing Equilibrium}
\label{app:global-window}

This appendix defines the interior, fully covered region used in our analysis. 
To simplify the expressions, we normalize prices as $P_i=p_i/(t\eta_0)$ and denote the normalized category value by $\lambda=(v-t/2)/(t\eta_0)$. A consumer who assesses the two products as equally good fits expects a mismatch cost of $t/2$ for either one. Thus, $\lambda$ is her willingness to pay for either product, measured in the same units as prices. Here $i\in\{B,N\}$ denotes the focal seller, and $-i$ denotes its rival.

\subsection{Demand and Candidate Prices}
\label{app:demand-kernels}

For a consumer group with accuracy $\eta_0/\rho$, where $\rho\in\{1,1/\kappa,1/\kappa^2\}$, expected utility from firm $B$ conditional on the fit assessment $Z$ satisfies
\[
 \frac{\mathbb E[u_B\mid Z]}{t\eta_0}
 =\lambda-P_B-\frac{Z-1/2}{\rho}.
\]
The purchase and seller-comparison thresholds are therefore thresholds in the assessment $Z$, rather than in true location $X$. For firm $N$, reflecting the assessment to $1-Z$ gives the same expressions with the seller's own price first. Because both $Z$ and $1-Z$ are uniform, define the purchasing fractions
\begin{align}
 C_\rho(P_i)
 &=\left[
 \frac12+\rho(\lambda-P_i)
 \right]_0^1,
 \label{eq:captive-kernel-app}\\
 G_\rho(P_i,P_{-i})
 &=\left[
 \min\left\{
 \frac12+\rho(\lambda-P_i),
 \frac12+\frac{\rho}{2}(P_{-i}-P_i)
 \right\}
 \right]_0^1,
 \label{eq:contested-kernel-app}
\end{align}
where $[z]_0^1=\min\{1,\max\{0,z\}\}$, $P_i$ is the focal firm's normalized price, and $P_{-i}$ is its rival's normalized price. The first expression is the fraction of a captive group that purchases from firm $i$. Captive consumers cannot buy from the rival, but retain the outside option. The second expression is the fraction of a comparison group that purchases from firm $i$: its product must be preferred to both the outside option and the rival's product. Accordingly, the first term inside the minimum is the purchase cutoff, and the second is the seller-comparison cutoff.

Under mode $m$ and access profile $A$, let $c_{i\rho}^{m,A}$ denote the mass captive to firm $i$ with accuracy index $\rho$, and let $w_\rho^{m,A}$ denote the mass comparing both sellers with that index. Multiplying each purchasing fraction by its group mass gives demand at normalized prices:
\begin{align}
 D_i^{m,A}(P_i,P_{-i};\lambda)
 &=\sum_\rho c_{i\rho}^{m,A}C_\rho(P_i)
 +\sum_\rho w_\rho^{m,A}G_\rho(P_i,P_{-i}).
 \label{eq:D-exact-app}
\end{align}

We now derive the candidate prices under the interior, fully covered market we focus on: all consumers purchase, and each comparison group divides between the two sellers. Then, we verify if these prices indeed generate our focal market condition in Appendices~\ref{app:coverage-bounds}-\ref{app:deviation-operator}.

For arbitrary prices, the interior, fully covered market holds strictly when
\begin{equation}
\begin{aligned}
 \lambda&>P_i+\frac1{2\rho}
 &&\text{for each captive group with }c_{i\rho}^{m,A}>0,\\
 \lambda&>\frac{P_B+P_N}{2},\qquad
 |P_B-P_N|<\frac1\rho
 &&\text{for each comparison group with }w_\rho^{m,A}>0.
\end{aligned}
\label{eq:covered-pattern-app}
\end{equation}
The first condition ensures that even the least willing captive consumer buys. The second condition ensures that comparison consumers prefer purchasing to the outside option and that both sellers have non-zero demand within each comparison group. Under these conditions, Equations~\eqref{eq:captive-kernel-app}-\eqref{eq:contested-kernel-app} simplify to
\[
 C_\rho(P_i)=1,\qquad
 G_\rho(P_i,P_{-i})=\frac12+\frac\rho2(P_{-i}-P_i).
\]
Substituting into Equation~\eqref{eq:D-exact-app} gives
\[
 D_i^{m,A}(P_i,P_{-i};\lambda)
 =\sum_\rho c_{i\rho}^{m,A}
 +\frac12\sum_\rho w_\rho^{m,A}
 +\frac{P_{-i}-P_i}{2}\sum_\rho\rho w_\rho^{m,A}.
\]
Based on this expression, we construct three aggregate quantities:
\[
 \delta_A^m=\sum_\rho(c_{B\rho}^{m,A}-c_{N\rho}^{m,A}),\qquad
 w_A^m=\sum_\rho w_\rho^{m,A},\qquad
 b_A^m=\sum_\rho\rho w_\rho^{m,A}.
\]
Here $\delta_A^m$ is the difference between the sellers' captive masses, $w_A^m$ is the mass comparing both products, and $b_A^m$ determines how comparison demand responds to a price difference. Since captive and comparison masses sum to one, demand becomes
\begin{align}
 D_B^{m,A}(P_B,P_N;\lambda)
 &=\frac{1+\delta_A^m}{2}-\frac{b_A^m}{2}(P_B-P_N),
 \label{eq:DB-affine-app}\\
 D_N^{m,A}(P_N,P_B;\lambda)
 &=\frac{1-\delta_A^m}{2}-\frac{b_A^m}{2}(P_N-P_B).
 \label{eq:DN-affine-app}
\end{align}
Accordingly, the candidate normalized prices are
\begin{equation}
 P_{B,A}^{m*}=\frac{3+\delta_A^m}{3b_A^m},\qquad
 P_{N,A}^{m*}=\frac{3-\delta_A^m}{3b_A^m}.
 \label{eq:master-prices-app}
\end{equation}

Equation~\eqref{eq:master-prices-app} presents the equilibrium prices only if they satisfy the below conditions: (1) both sellers attract some of the consumers who compare them (i.e., the comparison cutoff is within the Hotelling line), (2) every consumer purchases a product, and (3) neither seller can gain by deviating from the prices. We check the requirements for  these conditions to hold below.

\subsection{Conditions for Comparison Cutoff and Full Coverage}
\label{app:coverage-bounds}

We first check the conditions for the comparison cutoffs to be interior. At the candidate prices,
\begin{equation}
 P_{B,A}^{m*}-P_{N,A}^{m*}
 =\frac{2\delta_A^m}{3b_A^m}.
 \label{eq:price-gap-app}
\end{equation}
For a positive-mass comparison group with index $\rho$, substituting this price difference into the seller-comparison cutoff in Equation~\eqref{eq:contested-kernel-app} gives
\[
 \frac12+\frac{\rho}{2}(P_{N,A}^{m*}-P_{B,A}^{m*})
 =\frac12-\frac{\rho\delta_A^m}{3b_A^m}.
\]
Requiring this cutoff to lie strictly between zero and one is equivalent to
\begin{equation}
 |\delta_A^m|<\frac{3b_A^m}{2\rho}.
 \label{eq:generic-cutoff-app}
\end{equation}
We now use Equation~\eqref{eq:generic-cutoff-app} to obtain a sufficient condition that ensures interior comparison cutoffs under every mode and access profile. Note that consumers who do not use the agent and already know both products always compare the two sellers. These consumers have mass $(1-s)\alpha$ and $\rho=1$, so they alone contribute $(1-s)\alpha$ to $b_A^m$. Since $\delta_A^m$ is the share captive to the incumbent minus the share captive to the niche seller, the absolute size of this difference cannot exceed the total captive share, $1-w_A^m$. Also, only consumers outside this comparison group can be captive. Thus, we have
\[
 b_A^m\geq(1-s)\alpha,\qquad
 |\delta_A^m|\leq1-w_A^m\leq1-(1-s)\alpha.
\]
Applying these bounds to Equation~\eqref{eq:price-gap-app} gives
\[
 |P_{B,A}^{m*}-P_{N,A}^{m*}|
 \leq\frac{2[1-(1-s)\alpha]}{3(1-s)\alpha}.
\]
Since every comparison group has $\rho\leq1$, a price gap strictly smaller than one ensures that all comparison cutoffs are interior. The upper bound is strictly smaller than one exactly when
\[
 \frac{2[1-(1-s)\alpha]}{3(1-s)\alpha}<1
 \quad\Longleftrightarrow\quad (1-s)\alpha>\frac25.
\]
Thus $(1-s)\alpha>2/5$ ensures interior comparison cutoffs at the candidate prices under every mode and access profile.

Next, we check full coverage: at these candidate prices, both comparison shoppers and captive consumers must prefer purchasing to the outside option. Define $\mathcal H_{i,A}^m=\{\rho:c_{i\rho}^{m,A}>0\}$ as the set of accuracy indices with positive captive mass for firm $i$. Full coverage after profile $(m,A)$ is equivalent to
\begin{equation}
 \lambda\ge \underline\lambda_A^m
 =\max\left\{
 \frac1{b_A^m},
 \max_{\rho\in\mathcal H_{B,A}^m}
 \left(P_{B,A}^{m*}+\frac1{2\rho}\right),
 \max_{\rho\in\mathcal H_{N,A}^m}
 \left(P_{N,A}^{m*}+\frac1{2\rho}\right)
 \right\}.
 \label{eq:generic-coverage-app}
\end{equation}
A maximum over an empty $\mathcal H_{i,A}^m$ is omitted. The first term covers comparison shoppers. Their utility from the better of the two products is lowest at the seller-comparison cutoff, where it equals $t\eta_0[\lambda-(P_{B,A}^{m*}+P_{N,A}^{m*})/2]$. Since the average normalized price is $1/b_A^m$, these shoppers purchase whenever $\lambda\ge1/b_A^m$. For a captive group with index $\rho$, even the consumer with the least favorable assessment purchases if $\lambda\ge P_{i,A}^{m*}+1/(2\rho)$. The remaining terms impose this condition on every captive group.

We can obtain the exact common coverage bound without calculating each access profile separately. Combining the bounds on $b_A^m$ and $|\delta_A^m|$ above with the candidate prices in Equation~\eqref{eq:master-prices-app} gives
\[
 P_{i,A}^{m*}\leq\frac{4-(1-s)\alpha}{3(1-s)\alpha},\qquad
 \frac1{b_A^m}\leq\frac1{(1-s)\alpha}
 <\frac{4-(1-s)\alpha}{3(1-s)\alpha}.
\]
Every captive group has accuracy at most $\kappa\eta_0$: consumers using the agent compare both products when both firms grant access. Hence captive groups have $\rho\geq1/\kappa$, so $1/(2\rho)\leq\kappa/2$. Let $L$ denote the common lower bound on $\lambda$ for strict coverage across both modes and every access profile. The preceding inequalities bound every term in Equation~\eqref{eq:generic-coverage-app} by
\begin{equation}
L(\alpha,s,\kappa)
 =\frac{4-(1-s)\alpha}{3(1-s)\alpha}+\frac\kappa2.
 \label{eq:Lad-app}
\end{equation}
This bound is attained under incumbent-only access in delegation mode. In that case, only consumers who do not use the agent and know both products compare sellers, so $b_{(1,0)}^d=(1-s)\alpha$. All remaining consumers are captive to the incumbent, giving $\delta_{(1,0)}^d=1-(1-s)\alpha$ and an incumbent price equal to the first term in Equation~\eqref{eq:Lad-app}. Agent users are captive to the incumbent with index $1/\kappa$, so their strict coverage requires the additional $\kappa/2$. Therefore $\lambda>L$ is necessary and sufficient for strict coverage at the candidate prices under every mode and access profile.

\subsection{Conditions for an Interior Pricing Equilibrium}
\label{app:deviation-operator}

The preceding conditions ensure that the candidate prices generate full coverage and divide every comparison group between the sellers. They do not yet establish a pricing equilibrium: A seller could, for example, raise its price enough to give up comparison shoppers and earn a higher margin on its captive consumers. We therefore check whether either seller can gain by changing its price while holding its rival’s price fixed.

Fix a mode $m$, an access profile $A$, a feasible accuracy $\kappa$, and $\lambda>L$, with $(1-s)\alpha>2/5$. Let $\widetilde P_i$ be a deviating normalized price, holding the rival's price fixed at $P_{-i,A}^{m*}$. Denote by $\mathcal I_{i,A}^m(\lambda)$ the open interval of positive prices $\widetilde P_i$ satisfying Equation~\eqref{eq:covered-pattern-app} with this fixed rival price. Within this interval, all consumers strictly prefer purchasing to the outside option and every comparison group divides between the sellers. The interval contains $P_{i,A}^{m*}$ by the coverage and cutoff checks above. Demand is given by Equations~\eqref{eq:DB-affine-app}-\eqref{eq:DN-affine-app}, so the candidate price uniquely maximizes the firm's profit over this interval.

It remains to check prices outside $\mathcal I_{i,A}^m(\lambda)$. A price above
\begin{equation}
 \overline P_{i,A}^m(\lambda)
 =\max_{\rho:c_{i\rho}^{m,A}+w_\rho^{m,A}>0}
 \left\{\lambda+\frac1{2\rho}\right\}
 \label{eq:price-cap-app}
\end{equation}
gives zero demand, since no consumer obtains nonnegative expected utility from firm $i$. We can therefore restrict attention to prices between zero and this bound. The candidate price already maximizes the seller's profit within $\mathcal I_{i,A}^m(\lambda)$. It remains to compare this profit with the highest profit the seller can earn outside that interval. Using the full demand expression in Equation~\eqref{eq:D-exact-app}, we define the latter as
\begin{equation}
 \mathcal T_{i,A}^m(\lambda)
 =\max_{\widetilde P_i\in[0,\overline P_{i,A}^m(\lambda)]
 \setminus\mathcal I_{i,A}^m(\lambda)}
 \widetilde P_i D_i^{m,A}(\widetilde P_i,P_{-i,A}^{m*};\lambda).
 \label{eq:tail-value-app}
\end{equation}
The calculation requires checking only finitely many prices. As a firm's price changes, a group's purchasing fraction can become zero or one. For comparison shoppers, the constraint determining purchases can also switch between the outside option and the rival's offer. These changes occur when a cutoff reaches zero or one, or when the purchase and seller-comparison cutoffs coincide. Between these prices, demand is linear and profit is quadratic. Thus, we check profit at the endpoints of each price interval and, when profit is strictly concave within an interval, at any interior price where its derivative is zero.

Let $\pi_{i,A}^{m*}=t\eta_0P_{i,A}^{m*}D_i^{m,A}(P_{i,A}^{m*},P_{-i,A}^{m*};\lambda)$ be profit at the candidate prices. Across both modes and every access profile, define the upper bound $U$ as the infimum of the values of $\lambda>L$ at which some seller can match or exceed its candidate profit outside the interior pricing interval. This gives
\begin{equation}
 U(\alpha,s,\kappa)
 =\inf\left\{
 \lambda>L:
 \exists(m,A,i)\text{ with }
 \mathcal T_{i,A}^m(\lambda)\geq\frac{\pi_{i,A}^{m*}}{t\eta_0}
 \right\},
 \label{eq:UAD-app}
\end{equation}
with $U=+\infty$ if the set is empty.
When $L<\lambda<U$, every price outside the interval gives strictly less profit than the candidate price. Holding all other parameters fixed, an increase in $v$ raises $\lambda$ and weakly increases demand at any fixed deviating price, while profit at the fully covered candidate prices remains unchanged. Thus a strictly profitable deviation remains profitable at higher $v$.

These bounds concern a fixed accuracy $\kappa$. For accuracy design, the stronger restriction below maintains the same pricing regime throughout the feasible accuracy set:
\begin{equation}
(1-s)\alpha>\frac25,\qquad
\sup_{\kappa\in\mathcal K(\eta_0)}
L(\alpha,s,\kappa)
<\lambda<
\inf_{\kappa\in\mathcal K(\eta_0)}
U(\alpha,s,\kappa).
\label{eq:uniform-window-app}
\end{equation}

\paragraph{Equilibrium Support.}
Under Equation~\eqref{eq:uniform-window-app}, the candidate prices in Equation~\eqref{eq:master-prices-app} constitute a fully covered, interior Nash equilibrium under every mode and access profile at every feasible accuracy. The lower bound ensures coverage, and $(1-s)\alpha>2/5$ ensures interior comparison cutoffs. Each firm maximizes profit at its candidate price among prices that maintain full coverage and interior comparison cutoffs; the upper bound rules out gains from all remaining prices.

\subsection{Parameter Values in the Competitive Region
}
\label{app:nonempty-support}

Appendix~\ref{app:deviation-operator} characterizes the range of category values that supports the candidate prices. The category value must be high enough for all consumers to purchase, yet low enough that neither seller gains by raising its price and giving up comparison shoppers. We now establish that this range is nonempty. The following lemma gives sufficient conditions on the model primitives at a given agent accuracy. The argument applies to both modes and every access profile.

\begin{lemma}[
Sufficient Conditions for the Pricing Equilibrium]
Suppose $(1-s)\alpha>2/5$, $\kappa\in\mathcal K(\eta_0)$, and
\begin{equation}
\max\left\{
\frac{4-(1-s)\alpha}{3(1-s)\alpha}+\frac{\kappa}{2},
\frac{\kappa^2}{2}
\right\}
<\lambda
<\frac12+
\frac{[3+(1-s)(1-\alpha)]^2}
{18[1-(1-s)(1-\alpha)][1-(1-s)\alpha]}.
\label{eq:primitive-support-app}
\end{equation}
Then the candidate prices in Equation~\eqref{eq:master-prices-app} constitute a fully covered, interior pricing equilibrium under both modes and every access profile at that accuracy.
\label{lemma:sufficient-nonempty}
\end{lemma}

\begin{proof}[Proof of Lemma~\ref{lemma:sufficient-nonempty}]
Fix a mode and access profile, and suppress their indices on the group masses, demand, and candidate prices. Recall that $\lambda=(v/t-1/2)/\eta_0$. The proof has three steps. First, we apply Appendix~\ref{app:coverage-bounds} to verify full coverage and interior comparison cutoffs at the candidate prices. We then split deviations at $P_{-i}^*+1$ because even the baseline comparison shopper with the most favorable fit assessment would pay at most one normalized unit more for the seller's product than for its rival's. At or below this price, we use the linear demand formula to bound the seller's profit. Above it, the seller loses all baseline comparison shoppers, so we bound the profit it can earn from the remaining consumers.

\emph{(i) Interior comparison and full coverage.}
Under every access profile, non-adopters who know both products provide a baseline comparison mass of $(1-s)\alpha$. Since all accuracy indices satisfy $\rho\leq1$, the aggregate objects obey
\[
(1-s)\alpha\leq b\leq w\leq1,
\qquad |\delta|\leq1-w\leq1-(1-s)\alpha.
\]
The analytical prices therefore satisfy
\[
|P_B^*-P_N^*|
=\frac{2|\delta|}{3b}
\leq\frac{2[1-(1-s)\alpha]}{3(1-s)\alpha}<1,
\qquad
P_i^*\leq\frac{4-(1-s)\alpha}{3(1-s)\alpha}.
\]
The price-gap bound places every comparison cutoff strictly between zero and one. Captive groups have accuracy at most $\kappa\eta_0$, since adopters compare both products under bilateral access. Thus their indices satisfy $\rho\geq1/\kappa$, and the lower bound in Equation~\eqref{eq:primitive-support-app} gives $\lambda>P_i^*+1/(2\rho)$ for every captive group. It also gives $\lambda>1/b$, ensuring coverage of comparison shoppers.

\emph{(ii) Deviations with $\widetilde P_i\leq P_{-i}^*+1$.}
Hold the rival at $P_{-i}^*$. For every comparison group, $\rho\leq1$ implies that the unclipped seller-comparison fraction $1/2+\rho(P_{-i}^*-\widetilde P_i)/2$ is nonnegative. Taking the minimum with the purchase cutoff and clipping to $[0,1]$ can only reduce it. Captive purchasing fractions are at most one. Hence the demand is bounded:
\[
D_i(\widetilde P_i,P_{-i}^*;\lambda)
\leq\sum_\rho c_{i\rho}+\frac w2
-\frac b2(\widetilde P_i-P_{-i}^*).
\]
Multiplying this expression by $\widetilde P_i\geq0$ gives a strictly concave profit function maximized at the price $P_i^*$. The demand bound is attained at $P_i^*$ by part (i), so no deviation in this range increases profit.

\emph{(iii) Deviations with $\widetilde P_i>P_{-i}^*+1$.}
Every baseline comparison shopper has $\rho=1$ and therefore buys nothing from the deviating seller. The incumbent can therefore still sell to at most $1-(1-s)\alpha$ consumers. The niche seller can sell to at most $s$, since every non-adopter who knows its product belongs to the baseline comparison group.

We first show that normalized revenue per member of any remaining group is at most $\lambda-\tfrac12$. For $\widetilde P_i\leq\lambda-\tfrac12$, this follows because the purchasing fraction is at most one. For $\lambda-\tfrac12\leq\widetilde P_i\leq\lambda$, Equation~\eqref{eq:captive-kernel-app} and $\rho\leq1$ give
\[
\widetilde P_i C_\rho(\widetilde P_i)
\leq \widetilde P_i\bigl(\tfrac12+\lambda-\widetilde P_i\bigr)
\leq \lambda-\tfrac12.
\]
The quadratic decreases throughout this interval because $\lambda>3/2$ by Equation~\eqref{eq:primitive-support-app}, and its value at the left endpoint is $\lambda-\tfrac12$. Above $\lambda$, while demand is positive, the derivative of $\widetilde P_i C_\rho(\widetilde P_i)$ is $\tfrac12+\rho\lambda-2\rho\widetilde P_i<0$ because $\lambda>\kappa^2/2$ and $\rho\geq1/\kappa^2$. Revenue is thus at most its value $\lambda/2$ at $\widetilde P_i=\lambda$, and is zero once demand vanishes. The same bound applies to comparison shoppers because $G_\rho\leq C_\rho$.

We next compare these deviation profits with the profits at the candidate prices. Write $c_i=\sum_\rho c_{i\rho}$ for seller $i$'s total captive mass. Since $w=1-c_B-c_N$ and $\delta=c_B-c_N$, we have $3+\delta=2+w+2c_B$ and $3-\delta=2+w+2c_N$. Lemma~\ref{lem:firm-profits-main} and $b\leq w$ then give
\[
\frac{\pi_i^*}{t\eta_0}\geq \frac{(2+w+2c_i)^2}{18w}.
\]
The right-hand side increases with $c_i$ and decreases with $w$ for $0<w\leq1$. Under every profile, non-adopters who know only the incumbent remain captive to it. Thus $c_B\geq(1-s)(1-\alpha)$, $c_N\geq0$, and $w\leq1-(1-s)(1-\alpha)$. Substitution gives
\[
\frac{\pi_B^*}{t\eta_0}
\geq\frac{[3+(1-s)(1-\alpha)]^2}{18[1-(1-s)(1-\alpha)]},
\qquad
\frac{\pi_N^*}{t\eta_0}
\geq\frac{[3-(1-s)(1-\alpha)]^2}{18[1-(1-s)(1-\alpha)]}.
\]

By the upper bound in Equation~\eqref{eq:primitive-support-app}, the incumbent's deviation earns at most $[1-(1-s)\alpha](\lambda-\tfrac12)$, strictly below its candidate profit in normalized units. The niche seller's deviation earns at most $s(\lambda-\tfrac12)$. The same upper bound suffices for the niche seller because
\[
\frac{s}{1-(1-s)\alpha}
\leq \frac{[3-(1-s)(1-\alpha)]^2}{[3+(1-s)(1-\alpha)]^2}.
\]
Indeed, using $1-(1-s)\alpha=s+(1-s)(1-\alpha)$ and cross-multiplying reduces this inequality to $12s\leq[3-(1-s)(1-\alpha)]^2$. This holds because $(1-s)\alpha>2/5$ implies $12s+6(1-s)(1-\alpha)\leq12[1-(1-s)\alpha]<9$. Thus neither seller gains from a deviation above $P_{-i}^*+1$. Together, the three steps establish the stated equilibrium.
\end{proof}

\paragraph{An Example Parameter Region.}
Lemma~\ref{lemma:sufficient-nonempty} applies at every feasible agent accuracy whenever
\begin{equation}
\begin{gathered}
(1-s)\alpha>\frac45,\qquad
\frac14\leq\eta_0<1,\\
t\left(\frac12+\frac73\eta_0\right)
<v<
t\left(\frac12+3\eta_0\right).
\end{gathered}
\label{eq:nonempty-family-app}
\end{equation}
The restriction on $v$ gives $7/3<\lambda<3$. Since $\eta_0\geq1/4$, every feasible $\kappa$ satisfies $1\leq\kappa\leq1/\sqrt{\eta_0}\leq2$. Substituting this bound and $(1-s)\alpha>4/5$ into the two lower-bound terms of Equation~\eqref{eq:primitive-support-app} gives
\[
\frac{4-(1-s)\alpha}{3(1-s)\alpha}+\frac{\kappa}{2}
<\frac43+1=\frac73,
\qquad
\frac{\kappa^2}{2}\leq2<\frac73.
\]
The upper bound exceeds $3$ because
\[
\frac12+\frac{[3+(1-s)(1-\alpha)]^2}
{18[1-(1-s)(1-\alpha)][1-(1-s)\alpha]}
>\frac12+\frac{1}{2[1-(1-s)\alpha]}>3.
\]
Thus the candidate prices form a fully covered, interior equilibrium under both modes and every access profile throughout $\mathcal K(\eta_0)$.

\section{Pricing, Consumer-Surplus, and Profit Derivations}
\label{app:master-derivations}

The derivation below establishes Lemmas~\ref{lem:pricing-main}, \ref{lem:consumer-surplus-main}, and~\ref{lem:firm-profits-main}.

\subsection{Profile-Specific Quantities}
\label{app:profile-objects}

Appendix~\ref{app:demand-kernels} defines $\delta_A^m$, $w_A^m$, and $b_A^m$ directly from the captive and comparison group masses in Equation~\eqref{eq:D-exact-app}. For consumer welfare, we also need the fit information available to comparison shoppers. A group with index $\rho$ has assessment accuracy $\eta_0/\rho$, so define
\[
 h_A^m=\sum_\rho\frac{w_\rho^{m,A}}{\rho},\qquad
 \eta_0h_A^m=\sum_\rho w_\rho^{m,A}\frac{\eta_0}{\rho}.
\]
Thus $\eta_0h_A^m$ is the sum of assessment accuracies weighted by comparison-group mass. It enters the matching-benefit calculation below because these consumers can use fit information to choose between products. Captive consumers purchase the same product regardless of their assessment under full coverage.

Table~\ref{tab:profile-objects} applies these definitions to each mode and access profile. Discovery changes comparison and captive masses, i.e., $w_A^m$ and $\delta_A^m$. Agent accuracy changes $b_A^m$ and $h_A^m$. 

\begin{table}[htbp]
\centering
\caption{Objects Determining Equilibrium Prices and Consumer Surplus}
\label{tab:profile-objects}
\small
\setlength{\tabcolsep}{3.5pt}
\resizebox{\textwidth}{!}{%
\begin{tabular}{lcccc}
\toprule
Mode and access profile & $\delta_A^m$ & $w_A^m$ & $b_A^m$ & $h_A^m$ \\
\midrule
$A=(0,0)$ & $1-\alpha$ & $\alpha$ & $\alpha$ & $\alpha$ \\
Assistance mode, $A=(1,0)$ & $1-\alpha$ & $\alpha$ & $\alpha(1-s+s/\kappa)$ & $\alpha(1-s+s\kappa)$ \\
Delegation mode, $A=(1,0)$ & $1-(1-s)\alpha$ & $(1-s)\alpha$ & $(1-s)\alpha$ & $(1-s)\alpha$ \\
Assistance mode, $A=(0,1)$ & $(1-s)(1-\alpha)$ & $(1-s)\alpha+s$ & $(1-s)\alpha+s/\kappa$ & $(1-s)\alpha+s\kappa$ \\
Delegation mode, $A=(0,1)$ & $(1-s)(1-\alpha)-s$ & $(1-s)\alpha$ & $(1-s)\alpha$ & $(1-s)\alpha$ \\
$A=(1,1)$ & $(1-s)(1-\alpha)$ & $(1-s)\alpha+s$ & $(1-s)\alpha+s/\kappa^2$ & $(1-s)\alpha+s\kappa^2$ \\
\bottomrule
\end{tabular}}
\end{table}
\FloatBarrier

\subsection{Equilibrium Prices, Profits, and Consumer Surplus at True Fit}
\label{app:outcome-proofs}

\begin{proof}[Proof of Lemmas~\ref{lem:pricing-main}, \ref{lem:consumer-surplus-main}, and~\ref{lem:firm-profits-main}]
Fix $(m,A)$ and suppress these indices on the prices and aggregate objects. Appendix~\ref{app:demand-kernels} derives demand in Equations~\eqref{eq:DB-affine-app}--\eqref{eq:DN-affine-app} and the candidate prices in Equation~\eqref{eq:master-prices-app}. Appendix~\ref{app:deviation-operator} verifies that these prices are supported against every deviation. Substituting them into demand and multiplying prices by sales gives
\begin{align}
D_B^*&=\frac{3+\delta}{6},
&D_N^*&=\frac{3-\delta}{6},
\label{eq:master-demand-app}\\
\frac{\pi_B^*}{t\eta_0}
&=\frac{(3+\delta)^2}{18b},
&\frac{\pi_N^*}{t\eta_0}
&=\frac{(3-\delta)^2}{18b}.
\label{eq:master-profits-app}
\end{align}

Total payments divided by $t$ are
\begin{equation}
 \eta_0(P_B^*D_B^*+P_N^*D_N^*)
 =\eta_0\frac{9+\delta^2}{9b}.
 \label{eq:payments-app}
\end{equation}
For the welfare calculation, let $g$ index comparison groups, with mass $m_g$ and accuracy $\eta_g=\eta_0/\rho_g$. At equilibrium prices, consumers in group $g$ choose $B$ when their assessment falls below
\begin{equation}
 z_g^*=\frac12+\frac{\rho_g}{2}(P_N^*-P_B^*).
 \label{eq:cutoff-master-app}
\end{equation}
Under full coverage, captive consumers purchase from the same firm regardless of their assessment and have mean true transportation cost $t/2$. For a comparison group of accuracy $\eta_g$, a truthful report gives expected normalized transportation cost
\[
 \int_0^{z_g^*}x\,dx+\int_{z_g^*}^1(1-x)\,dx
 =\frac14+\left(z_g^*-\frac12\right)^2.
\]
An independent report produces a purchase uncorrelated with true location, giving mean cost $1/2$. Averaging the branches, group $g$'s per-consumer cost is
\begin{equation}
 \frac12-\frac{\eta_g}{4}
 +\eta_g\left(z_g^*-\frac12\right)^2
 =\frac12-\frac{\eta_0}{4\rho_g}
 +\frac{\eta_0\rho_g}{4}(P_N^*-P_B^*)^2.
 \label{eq:group-transport-app}
\end{equation}
Using $h=\sum_gm_g/\rho_g$, $b=\sum_gm_g\rho_g$, and the equilibrium price gap gives total expected transportation cost
\begin{equation}
 \frac{T_A^m}{t}
 =\frac12-\frac{\eta_0 h_A^m}{4}
 +\eta_0\frac{(\delta_A^m)^2}{9b_A^m}.
 \label{eq:transport-app}
\end{equation}
Subtracting payments and transportation costs from $v$ yields
\begin{equation}
\frac{CS_A^{m*}}{t}
=\frac vt-\frac12+\eta_0\left[
\frac{h_A^m}{4}-\frac{9+2(\delta_A^m)^2}{9b_A^m}
\right].
\label{eq:master-CS-app}
\end{equation}
Multiplying the normalized prices by $t\eta_0$ gives Lemma~\ref{lem:pricing-main}, and Equation~\eqref{eq:master-profits-app} gives Lemma~\ref{lem:firm-profits-main}. Since $\eta_0h=\sum_gm_g\eta_g$, the transportation cost in Equation~\eqref{eq:transport-app} and payments in Equation~\eqref{eq:payments-app} give the decomposition in Lemma~\ref{lem:consumer-surplus-main}. Total firm profit equals these payments. 
\end{proof}

Under bilateral access, consumers have the same information and purchase options under assistance mode and delegation mode. Demand at every price pair and the joint distribution of true fit and purchases therefore coincide across modes, giving identical equilibrium prices, profits, allocations, and consumer surplus. Under either one-sided access profile in delegation mode, all agent users purchase from the accessible seller in the fully covered equilibrium. The profile quantities $\delta$, $b$, and $h$ are independent of $\kappa$, so equilibrium prices, profits, and consumer surplus remain constant as accuracy changes while access stays fixed. Accuracy can still affect whether that access profile is an equilibrium.

\subsection{No-LLM benchmark}\label{app:benchmark}
\begin{lemma}[No-LLM Benchmark]\label{res:L1}
Without an LLM, equilibrium prices and individual profits are
\[
\begin{aligned}
p_{B0}&=\frac{t\eta_0(4-\alpha)}{3\alpha},
&p_{N0}&=\frac{t\eta_0(2+\alpha)}{3\alpha},\\
\pi_{B0}&=\frac{t\eta_0(4-\alpha)^2}{18\alpha},
&\pi_{N0}&=\frac{t\eta_0(2+\alpha)^2}{18\alpha}.
\end{aligned}
\]
Total firm profit and consumer surplus are
\[
\begin{aligned}
\Pi_0&=\frac{t\eta_0[9+(1-\alpha)^2]}{9\alpha},\\
CS_0&=v-\frac t2+t\eta_0\left[\frac\alpha4-
\frac{9+2(1-\alpha)^2}{9\alpha}\right].
\end{aligned}
\]
\end{lemma}

\begin{proof}[Proof of Lemma~\ref{res:L1}]
Without an LLM, only the consumers aware of the niche product compare firms. Thus $(\delta,b,h)=(1-\alpha,\alpha,\alpha)$. Substituting these values into the formulas derived in Appendix~\ref{app:outcome-proofs} gives the stated prices and profits. Summing the profits gives $\Pi_0$, and integrating true-fit utility as above gives $CS_0$. These outcomes do not depend on consumer adoption of the agent or the shopping mode because all purchases use baseline information and direct access.
\end{proof}

\section{Seller Access}\label{app:access}

\begin{proof}[Proof of Lemma~\ref{res:L2}]
If $N$ withholds access, access by $B$ leaves its profit numerator unchanged and reduces the comparison-demand coefficient from $\alpha$ to $\alpha(1-s+s/\kappa)$. If $N$ grants access, access by $B$ leaves the captive-demand imbalance unchanged and reduces that coefficient from $(1-s)\alpha+s/\kappa$ to $(1-s)\alpha+s/\kappa^2$. Both reductions are strict for $\kappa>1$. Hence $B$ strictly prefers to grant access for every informative calibration, regardless of $N$'s decision. 

Given incumbent access, the niche firm's normalized profits from granting and withholding access are, respectively,
\begin{equation}
 \frac{\pi_{N,(1,1)}(\kappa)}{t\eta_0}
 =\frac{[3-(1-s)(1-\alpha)]^2}
 {18[(1-s)\alpha+s/\kappa^2]},
 \qquad
 \frac{\pi_{N,(1,0)}^{a}(\kappa)}{t\eta_0}
 =\frac{(2+\alpha)^2}{18\alpha(1-s+s/\kappa)}.
 \label{eq:assistance-access-payoffs-app}
\end{equation}
The access threshold is determined by
\[
 \pi_{N,(1,1)}(\underline\kappa^{a})
 =\pi_{N,(1,0)}^{a}(\underline\kappa^{a}).
\]
Thus, the niche firm grants access if and only if the following polynomial is nonpositive:
\begin{equation}
\begin{split}
 \mathcal P_{a}(\kappa)
 ={}&1
 -\alpha\left[1+\frac{s(1-\alpha)}{2+\alpha}\right]^2\kappa
 -\alpha(1-s)\left[
 \frac{2(1-\alpha)}{2+\alpha}
 +\frac{s(1-\alpha)^2}{(2+\alpha)^2}
 \right]\kappa^2.
\end{split}
\label{eq:assistance-access-polynomial-app}
\end{equation}
This polynomial is strictly decreasing for $\kappa>0$, is positive at zero, and has exactly one positive root, $\underline\kappa^{a}$:
\begin{equation}
 \underline\kappa^{a}
 =\frac{2}{\displaystyle
 \alpha\left[1+\frac{s(1-\alpha)}{2+\alpha}\right]^2
 +\sqrt{\alpha^2\left[1+\frac{s(1-\alpha)}{2+\alpha}\right]^4
 +4\alpha(1-s)\left[
 \frac{2(1-\alpha)}{2+\alpha}
 +\frac{s(1-\alpha)^2}{(2+\alpha)^2}
 \right]}}.
\label{eq:assistance-threshold-closed-app}
\end{equation}
Moreover,
\[
 \mathcal P_{a}(1)
 =\frac{(1-\alpha)[4-\alpha^2-\alpha s(1-\alpha)]}
 {(2+\alpha)^2}>0,
\]
because $\alpha^2+\alpha s(1-\alpha)<\alpha<1$. Thus $\underline\kappa^{a}>1$. It has upper bound $\underline\kappa^{a}<1/\sqrt\alpha$. To see this, $(1-s)\alpha>2/5$ implies $s<3/5$ and $\sqrt\alpha>\sqrt{2/5}>3/5$, hence
\[
 0<s(1-\sqrt\alpha)<\frac6{25}<\frac14,
 \qquad
 \frac{1+\sqrt\alpha}{2+\alpha}\geq\frac23.
\]
The second inequality follows from $(1-\sqrt\alpha)(2\sqrt\alpha-1)>0$. Consequently,
\begin{align*}
 &\left[1+\frac{s(1-\alpha)}{2+\alpha}\right]^2
 (1-s+s\sqrt\alpha)\\
 &\quad\geq
 \left[1+\frac23s(1-\sqrt\alpha)\right]^2
 \left[1-s(1-\sqrt\alpha)\right]\\
 &\quad=
 1+\frac{s(1-\sqrt\alpha)}9
 \left[3-8s(1-\sqrt\alpha)-4s^2(1-\sqrt\alpha)^2\right]
 >1.
\end{align*}
The last bracket is larger than $3-2-1/4>0$. Substitution into the access polynomial yields
\begin{equation}
 \mathcal P_{a}(1/\sqrt\alpha)
 =\frac1s\left\{
 1-\left[1+\frac{s(1-\alpha)}{2+\alpha}\right]^2
 (1-s+s\sqrt\alpha)
 \right\}<0.
 \label{eq:assistance-threshold-above-root-alpha-app}
\end{equation}
Since the polynomial is strictly decreasing when $\kappa>0$, this establishes $\underline\kappa^{a}<1/\sqrt\alpha$.
\end{proof}

\begin{proof}[Proof of Lemma~\ref{res:L3}]
If the other firm withholds access, each firm strictly prefers to grant it. In particular,
\begin{equation}
 \frac{\pi_{B,(1,0)}^{d}}{\pi_{B0}}
 =\frac{[4-(1-s)\alpha]^2}{(1-s)(4-\alpha)^2}>1,
 \qquad
 \frac{\pi_{N,(0,1)}^{d}}{\pi_{N0}}
 =\frac{[2+\alpha+s(2-\alpha)]^2}{(1-s)(2+\alpha)^2}>1.
 \label{eq:delegation-unilateral-access-gains-app}
\end{equation}
Since $4-(1-s)\alpha=4-\alpha+s\alpha>4-\alpha$ and $2+\alpha+s(2-\alpha)>2+\alpha$, each squared term in the numerator exceeds the corresponding squared term in the denominator. Together with $1-s<1$, this implies that both profit ratios exceed one. Thus either firm gains by granting access when its rival withholds it, so $A=(0,0)$ is not an equilibrium under delegation mode.

When $N$ grants access, the incumbent grants access if and only if
\begin{equation}
 \frac{[3+(1-s)(1-\alpha)]^2}{(1-s)\alpha+s/\kappa^2}
 \geq
 \frac{[3+(1-s)(1-\alpha)-s]^2}{(1-s)\alpha}.
 \label{eq:delegation-incumbent-joining-app}
\end{equation}
When $B$ grants access, the niche firm grants access if and only if
\begin{equation}
 \frac{[3-(1-s)(1-\alpha)]^2}{(1-s)\alpha+s/\kappa^2}
 \geq
 \frac{[2+(1-s)\alpha]^2}{(1-s)\alpha}.
 \label{eq:delegation-niche-joining-app}
\end{equation}
These comparisons are equivalent to $\kappa\geq\underline\kappa_B^{d}$ and $\kappa\geq\underline\kappa_N^{d}$, respectively, where
\begin{align}
 \underline\kappa_B^{d}
 &=\frac{2+(1-s)(2-\alpha)}{
 \sqrt{(1-s)\alpha\{5+(1-s)(3-2\alpha)\}}},
 \label{eq:delegation-B-threshold-closed-app}\\
 \underline\kappa_N^{d}
 &=\frac{2+(1-s)\alpha}{
 \sqrt{(1-s)\alpha\{5+(1-s)(2\alpha-1)\}}}.
 \label{eq:delegation-N-threshold-closed-app}
\end{align}
We first establish that both thresholds exceed $1/\sqrt\alpha$. The denominators in Equations~\eqref{eq:delegation-B-threshold-closed-app}--\eqref{eq:delegation-N-threshold-closed-app} are positive. For the incumbent,
\begin{align*}
 &[2+(1-s)(2-\alpha)]^2
 -(1-s)\{5+(1-s)(3-2\alpha)\}\\
 &\qquad=3+s+4(1-s)(1-\alpha)+(1-s)^2(1-\alpha)^2>0.
\end{align*}
For the niche firm,
\begin{align*}
 &[2+(1-s)\alpha]^2
 -(1-s)\{5+(1-s)(2\alpha-1)\}\\
 &\qquad=\alpha(\alpha+2)+s(3-2\alpha^2)+s^2(1-\alpha)^2>0.
\end{align*}
Thus, we have $(\underline\kappa_B^{d})^2>1/\alpha$ and $(\underline\kappa_N^{d})^2>1/\alpha$. Next, comparing their squares gives
\begin{equation}
\begin{split}
 &(\underline\kappa_B^{d})^2-(\underline\kappa_N^{d})^2=\frac{4(1-\alpha)
 \{3(3-s)-(1-s)^2(1-\alpha)^2\}}
 {\alpha\{5+(1-s)(3-2\alpha)\}\{5+(1-s)(2\alpha-1)\}}
 >0.
\end{split}
\label{eq:delegation-threshold-order-app}
\end{equation}
Hence $\underline\kappa_N^{d}<\underline\kappa_B^{d}$. For $\kappa\geq\underline\kappa_B^{d}$, both firms grant access when the other does, so bilateral access is the unique delegation mode equilibrium. For $\underline\kappa_N^{d}\leq\kappa<\underline\kappa_B^{d}$, $N$ grants access regardless of $B$'s action, while $B$ withholds when $N$ grants access; the unique equilibrium is niche-only. For $\kappa<\underline\kappa_N^{d}$, each firm grants access when the other withholds but withholds when the other grants access, yielding both one-sided pure equilibria.
\end{proof}

\begin{proof}[Proof of Proposition~\ref{res:P1}]
Combining the bounds obtained above yields
\begin{equation}
 1<\underline\kappa^{a}<\frac1{\sqrt\alpha}
 <\underline\kappa_N^{d}<\underline\kappa_B^{d}.
 \label{eq:joint-threshold-order-app}
\end{equation}
Combining these cases with the assistance mode threshold and Equation~\eqref{eq:joint-threshold-order-app} gives the four joint regions. 
\end{proof}

\begin{proof}[Proof of Corollary~\ref{res:C1}]
Differentiating the delegation mode thresholds in Equations~\eqref{eq:delegation-B-threshold-closed-app}--\eqref{eq:delegation-N-threshold-closed-app}, we have
\begin{align}
 \frac{\partial\underline\kappa_B^{d}}{\partial s}
 &=\frac{\alpha(\underline\kappa_B^{d})^3[10+(1-s)(2-3\alpha)]}
 {2[2+(1-s)(2-\alpha)]^3}>0,
 \label{eq:delegation-B-adoption-derivative-app}\\
 \frac{\partial\underline\kappa_N^{d}}{\partial s}
 &=\frac{\alpha(\underline\kappa_N^{d})^3[10-(1-s)(4-3\alpha)]}
 {2[2+(1-s)\alpha]^3}>0.
 \label{eq:delegation-N-adoption-derivative-app}
\end{align}

For assistance mode, evaluation of Equation~\eqref{eq:assistance-access-polynomial-app} at $(2+\alpha)/(1+2\alpha)$ gives
\begin{equation}
 \mathcal P_{a}\left(\frac{2+\alpha}{1+2\alpha}\right)
 =\frac{(1-\alpha)^2
 \{(2+\alpha)(1+\alpha s)+\alpha(1-\alpha)s^2\}}
 {(2+\alpha)(1+2\alpha)^2}>0.
 \label{eq:assistance-threshold-adoption-bound-app}
\end{equation}
Since the polynomial is strictly decreasing when $\kappa>0$, we have
\[
 \underline\kappa^{a}>\frac{2+\alpha}{1+2\alpha},
 \qquad
 1-\frac1{\underline\kappa^{a}}>\frac{1-\alpha}{2+\alpha}.
\]
Differentiation at $\underline\kappa^{a}$ yields
\begin{equation}
 \frac{\partial\underline\kappa^{a}}{\partial s}
 =
 \frac{\displaystyle
 \frac{\alpha(1-\alpha)}{2+\alpha}
 (\underline\kappa^{a})^3
 \left\{2\left[1+\frac{s(1-\alpha)}{2+\alpha}\right]
 \left(1-\frac1{\underline\kappa^{a}}\right)
 -\frac{1-\alpha}{2+\alpha}\right\}}
 {\displaystyle
 2-\alpha\left[1+\frac{s(1-\alpha)}{2+\alpha}\right]^2\underline\kappa^{a}}
 >0.
 \label{eq:assistance-adoption-derivative-app}
\end{equation}
To see this, recall that $\mathcal P_a(\underline\kappa^a)=0$, which gives
\[
\alpha\left[1+\frac{s(1-\alpha)}{2+\alpha}\right]^2
\underline\kappa^a=1-\alpha(1-s)\left[
\frac{2(1-\alpha)}{2+\alpha}
+\frac{s(1-\alpha)^2}{(2+\alpha)^2}
\right](\underline\kappa^a)^2<1.
\]
The denominator in Equation~\eqref{eq:assistance-adoption-derivative-app}
is therefore greater than one and hence strictly positive. The numerator is also strictly positive because $1-1/\underline\kappa^{a}>(1-\alpha)/(2+\alpha)>0$ and $1+s(1-\alpha)/(2+\alpha)>1$.

All three access thresholds therefore increase with consumer adoption of the agent.
\end{proof}

\section{Consumer Welfare Comparison and Accuracy Design}\label{app:outcomes}

\begin{proof}[Proof of Theorem~\ref{res:T1}]
For incumbent-only access under assistance mode, we have
\begin{equation}
\frac{CS_{(1,0)}^{a}(\kappa)-CS_0}{t\eta_0}
=s(\kappa-1)\left[
\frac{\alpha}{4}
-\frac{9+2(1-\alpha)^2}{9\alpha[(1-s)\kappa+s]}
\right].
\label{eq:CS-assistance-incumbent-gain-app}
\end{equation}
Every incumbent-only assistance mode equilibrium has $1\leq\kappa<\underline\kappa^{a}<1/\alpha$. Hence $(1-s)\kappa+s\leq\kappa<1/\alpha$, so $\{9+2(1-\alpha)^2\}/\{9\alpha[(1-s)\kappa+s]\}>1$, while $\alpha/4<1/4$. Consumer surplus is therefore strictly below $CS_0$ for $\kappa>1$ and equals $CS_0$ at $\kappa=1$.

For one-sided access under delegation mode, we have
\begin{align}
\frac{CS_{(1,0)}^{d}-CS_0}{t\eta_0}
&=-\frac{s[\alpha^2(1-s)+44]}{36\alpha(1-s)}<0,
\label{eq:CS-delegation-incumbent-gain-app}\\
\frac{CS_{(0,1)}^{d}-CS_0}{t\eta_0}
&=-\frac{s[\alpha^2(1-s)+32\alpha(1-s)+32s+12]}{36\alpha(1-s)}<0,
\label{eq:CS-delegation-niche-gain-app}\\
\frac{CS_{(0,1)}^{d}-CS_{(1,0)}^{d}}{t\eta_0}
&=\frac{8s(1-\alpha)}{9\alpha}>0.
\label{eq:CS-delegation-order-app}
\end{align}

Under bilateral access, we have
\begin{align}
\frac{CS_{(1,1)}(\kappa)-CS_0}{t\eta_0}
={}&\frac{s(\kappa^2-\alpha)}4+\frac{s\{9+2(1-\alpha)^2
-\alpha\kappa^2[9-2(1-s)(1-\alpha)^2]\}}
{9\alpha[(1-s)\alpha\kappa^2+s]}.
\label{eq:CS-bilateral-gain-app}
\end{align}
Multiplying by the positive factor $36\alpha[(1-s)\alpha\kappa^2+s]/s$ shows that bilateral access gives a gain precisely when
\[
\begin{aligned}
&9\alpha[(1-s)\alpha\kappa^2+s](\kappa^2-\alpha)+4\{9+2(1-\alpha)^2
-\alpha\kappa^2[9-2(1-s)(1-\alpha)^2]\}>0.
\end{aligned}
\]
Equality gives $CS_{(1,1)}=CS_0$; a negative left-hand side gives $CS_{(1,1)}<CS_0$.

Next, we derive a sufficient condition for a gain. Suppose $\kappa^2\leq1/\alpha$. Relative to the no-LLM benchmark, discovery and better fit information increase the direct matching benefit by $t\eta_0s(\kappa^2-\alpha)/4>0$, since $\kappa\geq1$ and $\alpha<1$. In addition, the combined cost of payments and price-induced mismatch is smaller:
\[
\frac{9+2(1-s)^2(1-\alpha)^2}
{9[(1-s)\alpha+s/\kappa^2]}
<
\frac{9+2(1-\alpha)^2}{9\alpha}.
\]
The left-hand numerator is strictly smaller than the right-hand numerator, while its denominator is weakly larger because $1/\kappa^2\geq\alpha$. Both changes therefore raise consumer surplus, giving $CS_{(1,1)}(\kappa)>CS_0$.

Finally, Equation~\eqref{eq:joint-threshold-order-app} establishes
$\underline\kappa^{a}<1/\sqrt{\alpha}$.
Thus the assistance mode access threshold satisfies this sufficient condition whenever it is feasible:
\begin{equation}
CS_{(1,1)}(\underline\kappa^{a})>CS_0.
\label{eq:CS-assistance-boundary-positive-app}
\end{equation}

Now, we show that bilateral access can also harm consumers with an example. Consider
\[
\alpha=\frac9{10},\qquad s=\frac1{20},\qquad
\eta_0=\frac14,\qquad v=\frac98t,\qquad t>0,
\]
so that $\mathcal K(\eta_0)=[1,2]$ and $\lambda=5/2$. For every feasible accuracy, the lower bound in Equation~\eqref{eq:primitive-support-app} is at most $1142/513$, while its upper bound is $215201/47241$. Since
\[
\frac{1142}{513}<\frac52<\frac{215201}{47241},
\]
Lemma~\ref{lemma:sufficient-nonempty} ensures that the pricing equilibrium is fully covered and interior under every mode and access profile throughout the feasible accuracy set. At $\kappa=\sqrt2$, both modes sustain bilateral access because
\[
\underline\kappa^{a}<\sqrt{\frac{10}{9}}<\sqrt2,
\qquad
(\underline\kappa_B^{d})^2=\frac{41209}{23332}<2.
\]
Nevertheless, substitution into Equation~\eqref{eq:CS-bilateral-gain-app} gives
\[
\frac{CS_{(1,1)}(\sqrt2)-CS_0}{t\eta_0}
=-\frac{16127}{1425600}<0.
\]
Thus bilateral access can strictly lower consumer surplus under either mode. Together with the gain at the assistance mode access threshold, this establishes that bilateral access can benefit or harm consumers.
\end{proof}

\Needspace{4\baselineskip}
\begin{proof}[Proof of Proposition~\ref{res:P3}]
We compare the equilibrium access outcomes in Figure~\ref{fig:access-comparison}, holding all parameters fixed. Equation~\eqref{eq:CS-delegation-order-app} shows that niche-only access gives higher consumer surplus than incumbent-only access under delegation mode. Thus, whenever delegation mode has one-sided access, it suffices to show that assistance mode gives more consumer surplus than the niche-only outcome.

\emph{(i) Regions II and III: bilateral access under assistance mode.}
Substituting the profile quantities into Equation~\eqref{eq:master-CS-app} gives
\begin{align}
&\frac{CS_{(1,1)}(\kappa)-CS_{(0,1)}^{d}}{t\eta_0}\notag\\
&\quad=\frac{s}{36(1-s)\alpha[(1-s)\alpha\kappa^2+s]}
\Bigl\{9(1-s)^2\alpha^2\kappa^4\notag\\
&\qquad +(1-s)\alpha\kappa^2[17s-16(1-s)(1-\alpha)]
+4\bigl[9+2((1-s)(1-\alpha)-s)^2\bigr]\Bigr\}.
\label{eq:CS-bilateral-delegation-order-app}
\end{align}
The denominator is positive. To determine the numerator's sign, rewrite the expression in braces as
\[
\begin{aligned}
&9[(1-s)\alpha\kappa^2-2]^2\\
&\quad +(1-s)\alpha\kappa^2[36+17s-16(1-s)(1-\alpha)]
+8[(1-s)(1-\alpha)-s]^2.
\end{aligned}
\]
The first and third terms are nonnegative, and the second is strictly positive because its bracket exceeds $20$. Hence bilateral access under assistance mode gives strictly higher consumer surplus than either one-sided outcome under delegation mode.

\Needspace{7\baselineskip}
\emph{(ii) Region I: incumbent-only access under assistance mode.}
The consumer surplus difference is
\begin{align*}
\frac{CS_{(1,0)}^{a}(\kappa)-CS_{(0,1)}^{d}}{t\eta_0}
={}&\frac{s\alpha\kappa}{4}
+\frac{9+2[(1-s)(1-\alpha)-s]^2}{9(1-s)\alpha}-\frac{\kappa[9+2(1-\alpha)^2]}
{9\alpha[(1-s)\kappa+s]}.
\end{align*}
The difference between the second and third terms above has the positive common denominator $9(1-s)\alpha[(1-s)\kappa+s]$, which gives us the factored expression:
\begin{align}
&[9+2((1-s)(1-\alpha)-s)^2][(1-s)\kappa+s]
-(1-s)\kappa[9+2(1-\alpha)^2]\notag\\
=&s\Bigl\{9+2((1-s)(1-\alpha)-s)^2-4(1-s)\kappa(1-\alpha)(2-\alpha)
+2s(1-s)\kappa(2-\alpha)^2\Bigr\}.
\label{eq:CS-first-region-cost-order-app}
\end{align}
To verify the sign of Equation~\eqref{eq:CS-first-region-cost-order-app}, only its negative term needs a bound. Our restriction $(1-s)\alpha>2/5$ implies $\alpha>2/5$, while region I and the threshold ordering imply $\kappa<\underline\kappa^{a}<1/\sqrt\alpha<5/3$. Consequently,
\[
4(1-s)\kappa(1-\alpha)(2-\alpha)
<4\cdot\frac53\cdot\frac35\cdot\frac85
=\frac{32}{5}<9.
\]
Thus,
\[
CS_{(1,0)}^{a}(\kappa)>CS_{(0,1)}^{d}>CS_{(1,0)}^{d}.
\]

\emph{(iii) Region IV: bilateral access under both modes.}
As established in Appendix~\ref{app:outcome-proofs}, bilateral access gives identical information, purchase options, and equilibrium prices under the two modes. Hence $CS^{a}(\kappa)=CS^{d}(\kappa)=CS_{(1,1)}(\kappa)$ in region IV.
\end{proof}

\begin{proof}[Proof of Theorem~\ref{res:T2}]
Hold $s,\alpha,\eta_0,t,v$ fixed. Under assistance mode, we maximize $CS^{a}(\kappa)$. Under delegation mode, we maximize $\underline{CS}^{d}(\kappa)$, the lower consumer surplus across access equilibria at each accuracy. Recall that $k_a=\underline\kappa^{a}$ and $k_d=\underline\kappa_B^{d}$ are the bilateral-access thresholds.

\emph{(i) Why only the bilateral access threshold and maximum feasible accuracy can be optimal.}
Under bilateral access,
\begin{equation}
\frac{1}{t\eta_0}\frac{dCS_{(1,1)}(\kappa)}{d\kappa}
=\frac{s\kappa}{2}
-\frac{2s\kappa[9+2(1-s)^2(1-\alpha)^2]}
{9[(1-s)\alpha\kappa^2+s]^2}.
\label{eq:CS-bilateral-accuracy-app}
\end{equation}

Consequently,
\[
\partial_\kappa CS_{(1,1)}(\kappa)>0
\quad\Longleftrightarrow\quad
\kappa^2>
\frac{2\sqrt{9+2(1-s)^2(1-\alpha)^2}-3s}{3(1-s)\alpha}.
\]
The derivative is negative when $\kappa^2$ is below the right-hand side, zero at equality, and positive above it. Thus consumer surplus decreases and then increases as accuracy rises. The accuracy at which it changes direction may lie outside the feasible range.

We next show that consumer surplus is still decreasing at both bilateral-access thresholds. The right-hand side above exceeds the square of either threshold:
\begin{align*}
\frac{2\sqrt{9+2(1-s)^2(1-\alpha)^2}-3s}{3(1-s)\alpha}
&>\frac{2-s}{(1-s)\alpha}
>(\underline\kappa_B^{d})^2
>(\underline\kappa^{a})^2.
\end{align*}
The first inequality uses the strict inequality $\sqrt{9+2(1-s)^2(1-\alpha)^2}>3$. For the second, substitute the incumbent's delegation mode threshold from Appendix~\ref{app:access} and use
\[
(2-s)[5+(1-s)(3-2\alpha)]
-[2+(1-s)(2-\alpha)]^2
=1+2\alpha(1-s)-(1-s)^2(1-\alpha)^2>0.
\]
Starting from either access threshold, consumer surplus therefore falls as accuracy rises. Over the feasible bilateral interval $[k_m,1/\sqrt{\eta_0}]$, it either decreases throughout or decreases and then increases. If $k_m<1/\sqrt{\eta_0}$, every accuracy strictly between these two limits gives less consumer surplus than at least one of them. We consequently need to compare only the access threshold, $k_m$, with maximum feasible accuracy, $1/\sqrt{\eta_0}$.

Whenever bilateral access is feasible under assistance mode, its threshold gives more than $CS_0$, whereas every one-sided equilibrium gives at most $CS_0$. Under delegation mode, every bilateral outcome strictly exceeds both one-sided values by the proof of Proposition~\ref{res:P3}. Thus the optimum lies at one of the two bilateral endpoints whenever bilateral access is feasible.

\emph{(ii) Comparing the access threshold with maximum feasible accuracy.}
For any feasible accuracy $\kappa<1/\sqrt{\eta_0}$ that sustains bilateral access, we have
\begin{align}
&\frac{CS_{(1,1)}(1/\sqrt{\eta_0})-CS_{(1,1)}(\kappa)}{t\eta_0}\notag\\
&\quad=\frac{s(1-\eta_0\kappa^2)}
{36\eta_0[(1-s)\alpha+s\eta_0][(1-s)\alpha\kappa^2+s]}
\Bigl\{9[(1-s)\alpha+s\eta_0][(1-s)\alpha\kappa^2+s]\notag\\
&\hspace{51mm}
-4\eta_0[9+2(1-s)^2(1-\alpha)^2]\Bigr\}.
\label{eq:CS-endpoint-comparison-app}
\end{align}
All factors outside the braces are positive.

When $k_m<1/\sqrt{\eta_0}$, set $\kappa=k_m$ in Equation~\eqref{eq:CS-endpoint-comparison-app}. Solving for the baseline accuracy at which the expression in braces equals zero gives
\begin{equation}\label{eq:app-consumer-cutoff-A}
\widehat\eta_{CS}^{a}(s,\alpha)=
\frac{9(1-s)\alpha[(1-s)\alpha(\underline\kappa^{a})^2+s]}
{4[9+2(1-s)^2(1-\alpha)^2]
-9s[(1-s)\alpha(\underline\kappa^{a})^2+s]},
\end{equation}
\begin{equation}\label{eq:app-consumer-cutoff-D}
\widehat\eta_{CS}^{d}(s,\alpha)=
\frac{9(1-s)\alpha[(1-s)\alpha(\underline\kappa_B^{d})^2+s]}
{4[9+2(1-s)^2(1-\alpha)^2]
-9s[(1-s)\alpha(\underline\kappa_B^{d})^2+s]}.
\end{equation}
The denominators are positive, and $0<\widehat\eta_{CS}^{m}<1/k_m^2$. These inequalities follow from consumer surplus being strictly decreasing at each access threshold, as established in part (i). The expression in braces is positive when $\eta_0<\widehat\eta_{CS}^{m}$ and negative when $\eta_0>\widehat\eta_{CS}^{m}$. Thus maximum feasible accuracy is uniquely optimal below the cutoff, the access threshold is uniquely optimal above it, and the two endpoints tie at equality. If $k_m=1/\sqrt{\eta_0}$, the endpoints coincide and this single feasible bilateral accuracy is uniquely optimal. Combining these cases gives the maximizing set:
\[
\begin{cases}
\{1/\sqrt{\eta_0}\},&\eta_0<\widehat\eta_{CS}^{m},\\[2pt]
\{k_m,1/\sqrt{\eta_0}\},&\eta_0=\widehat\eta_{CS}^{m},\\[2pt]
\{k_m\},&\widehat\eta_{CS}^{m}<\eta_0\leq1/k_m^2.
\end{cases}
\]

\emph{(iii) Bilateral access is infeasible.}
If $\eta_0>1/k_m^2$, all feasible accuracies yield one-sided access in mode $m$.
For incumbent-only access under assistance mode,
\begin{equation}
\frac{1}{t\eta_0}\frac{dCS_{(1,0)}^{a}(\kappa)}{d\kappa}
=s\left[\frac{\alpha}{4}
-\frac{9+2(1-\alpha)^2}{9\alpha[(1-s)\kappa+s]^2}\right]<0
\label{eq:CS-assistance-incumbent-accuracy-app}
\end{equation}
throughout its equilibrium branch. Hence, if bilateral access is infeasible under assistance mode, $\kappa=1$ is uniquely optimal.

Under delegation mode, both one-sided outcomes are constant in accuracy. Consequently, when bilateral access is infeasible,
\[
\operatorname*{arg\,max}_{\kappa\in\mathcal K(\eta_0)}
\underline{CS}^{d}(\kappa)
=\begin{cases}
[\underline\kappa_N^{d},1/\sqrt{\eta_0}],
&\underline\kappa_N^{d}\leq1/\sqrt{\eta_0}<\underline\kappa_B^{d},\\
[1,1/\sqrt{\eta_0}],
&1/\sqrt{\eta_0}<\underline\kappa_N^{d}.
\end{cases}
\]
\end{proof}

\begin{proof}[Proof of Corollary~\ref{res:C2}]
We choose the highest accuracy when several accuracies maximize consumer surplus.

\emph{(i) Optimal agent accuracy.}
If bilateral access is infeasible under delegation mode, the proof of Theorem~\ref{res:T2} shows that its highest maximizing accuracy is $\kappa_{CS}^{d}=1/\sqrt{\eta_0}$. This is the largest feasible accuracy, so $\kappa_{CS}^{d}\geq\kappa_{CS}^{a}$.

Now suppose bilateral access is feasible under delegation mode. It is then also feasible under assistance mode, because $k_a<k_d$ by Proposition~\ref{res:P1}. Each mode chooses its access threshold or maximum feasible accuracy. If assistance mode chooses $k_a$, either choice under delegation mode is larger. If assistance mode instead chooses $1/\sqrt{\eta_0}$, then
\[
CS_{(1,1)}(1/\sqrt{\eta_0})
\geq CS_{(1,1)}(k_a)
>CS_{(1,1)}(k_d).
\]
The first inequality follows from its optimal choice. The second follows because bilateral consumer surplus strictly decreases between $k_a$ and $k_d$, as shown in the proof of Theorem~\ref{res:T2}. Delegation mode therefore also chooses $1/\sqrt{\eta_0}$. In all cases,
\[
\kappa_{CS}^{d}\geq\kappa_{CS}^{a}.
\]

\emph{(ii) Optimal consumer welfare.}
The welfare comparison follows directly from
\[
CS^{a}(\kappa_{CS}^{a})
\geq CS^{a}(\kappa_{CS}^{d})
\geq\underline{CS}^{d}(\kappa_{CS}^{d}).
\]
The first inequality holds because assistance mode chooses its own consumer-optimal accuracy. The second is Proposition~\ref{res:P3}'s comparison of the modes at the same accuracy.
\end{proof}

\begin{proof}[Proof of Corollary~\ref{res:C3}]
First hold access fixed. Under bilateral access, differentiating Equation~\eqref{eq:master-CS-app} with respect to the share $s$ of consumers using the agent gives
\[
\begin{aligned}
\frac{\partial_s CS_{(1,1)}}{t\eta_0}
={}&\frac{\kappa^2-\alpha}{4}
+\frac{\kappa^2}{9[(1-s)\alpha\kappa^2+s]^2}
\Bigl\{9(1-\alpha\kappa^2)+2(1-s)(1-\alpha)^2[(1-s)\alpha\kappa^2+1+s]\Bigr\}.
\end{aligned}
\]
When $\kappa^2\leq1/\alpha$, the first term is strictly positive and the second is nonnegative, so greater consumer use raises consumer surplus. At higher agent accuracy, the derivative can be negative. For example, at $\alpha=9/10$, $s=1/20$, and $\kappa=\sqrt2$,
\[
\frac{\partial_s CS_{(1,1)}}{t\eta_0}
=-\frac{27619}{116160}<0.
\]
The proof of Theorem~\ref{res:T1} verifies bilateral access under both modes and the competitive-region restrictions at these parameters, with $\eta_0=1/4$ and $v=9t/8$. Thus a small increase in consumer adoption can strictly lower consumer surplus under both modes while bilateral access remains unchanged.

Under one-sided access, we have
\[
\begin{aligned}
\partial_s CS_{(1,0)}^{a}
&=t\eta_0(\kappa-1)\left[
\frac\alpha4
-\frac{\kappa[9+2(1-\alpha)^2]}{9\alpha[(1-s)\kappa+s]^2}\right]\leq0,\\
\partial_s CS_{(1,0)}^{d}
&=-t\eta_0\left[\frac\alpha{36}+\frac{11}{9\alpha(1-s)^2}\right]<0,\\
\partial_s CS_{(0,1)}^{d}
&=t\eta_0\left[-\frac\alpha{36}-\frac{11}{9\alpha(1-s)^2}
+\frac{8(1-\alpha)}{9\alpha}\right]<0.
\end{aligned}
\]
Under assistance mode, the inequality is strict for $\kappa>1$ on the incumbent-only equilibrium branch; equality holds at $\kappa=1$. Under delegation mode, both one-sided derivatives are strictly negative. The signs follow from $\kappa<\underline\kappa^{a}<1/\alpha$ and $11/(1-s)^2>8(1-\alpha)$. These comparisons provide further cases in which greater consumer use reduces consumer surplus without changing access.

Greater consumer adoption of the agent can also reduce consumer surplus by causing a seller to withhold access. Corollary~\ref{res:C1} shows that both bilateral-access thresholds increase with consumer use, so bilateral access can be lost even when $\kappa$ stays fixed. Under assistance mode, consumer surplus at the access threshold exceeds $CS_0$, whereas the incumbent-only outcome immediately after the niche firm withdraws access gives less than $CS_0$, by Equations~\eqref{eq:CS-assistance-boundary-positive-app} and~\eqref{eq:CS-assistance-incumbent-gain-app}. Under delegation mode, Equation~\eqref{eq:CS-bilateral-delegation-order-app} shows that bilateral consumer surplus strictly exceeds the niche-only outcome that follows the incumbent's withdrawal. Consumer surplus therefore falls discretely when either mode loses bilateral access.
\end{proof}

\section{Firm Profit Comparison and Accuracy Design}\label{app:distribution}\label{app:profit-design}

\begin{proof}[Proof of Proposition~\ref{res:P4}]
\emph{(i) Incumbent losses under assistance mode.}
We first identify when the incumbent earns less than without an LLM. Under bilateral access, we have
\begin{equation}
\frac{\pi_{B,(1,1)}(\kappa)-\pi_{B0}}{t\eta_0}
=\frac{s\{\alpha\kappa^2[9-(1-s)(1-\alpha)^2]
-(4-\alpha)^2\}}
{18\alpha[(1-s)\alpha\kappa^2+s]}.
\label{eq:profit-incumbent-bilateral-baseline-app}
\end{equation}
The denominator is positive, so the incumbent earns less than its benchmark exactly when
\[
\kappa^2<\frac{(4-\alpha)^2}{\alpha[9-(1-s)(1-\alpha)^2]}.
\]
Define the cutoff by
\begin{equation}\label{eq:app-incumbent-baseline-cutoff}
\widehat\kappa_{B0}(s,\alpha)
=\frac{4-\alpha}{\sqrt{\alpha[9-(1-s)(1-\alpha)^2]}}.
\end{equation}
Under incumbent-only access, by contrast,
\[
\pi_{B,(1,0)}^{a}(\kappa)
=\frac{\pi_{B0}}{1-s+s/\kappa}\geq\pi_{B0},
\]
because $\kappa\geq1$. Thus losses arise only under bilateral access. Combining the cutoff with the assistance mode access rule gives the exact loss interval
\[
[\underline\kappa^{a},\widehat\kappa_{B0})\cap\mathcal K(\eta_0).
\]
This interval is nonempty whenever the access threshold is feasible: $\underline\kappa^{a}<1/\sqrt\alpha$ by Equation~\eqref{eq:joint-threshold-order-app}, whereas $\widehat\kappa_{B0}>1/\sqrt\alpha$, as $(4-\alpha)^2>9$ and $9-(1-s)(1-\alpha)^2<9$. Hence the incumbent strictly loses at the assistance mode access threshold and continues to lose until accuracy reaches $\widehat\kappa_{B0}$.

\emph{(ii) Niche profit under assistance mode.}
When only the incumbent grants access, the niche firm's profit satisfies
\[
\pi_{N,(1,0)}^{a}(\kappa)
=\frac{\pi_{N0}}{1-s+s/\kappa}\geq\pi_{N0}.
\]
At the assistance mode access threshold, the niche firm is indifferent between granting and withholding access:
\begin{equation}
\pi_{N,(1,1)}(\underline\kappa^{a})
=\pi_{N,(1,0)}^{a}(\underline\kappa^{a})>\pi_{N0}.
\label{eq:profit-niche-assistance-boundary-app}
\end{equation}
The strict inequality follows from $\underline\kappa^{a}>1$. Bilateral niche profit then strictly increases with $\kappa$, so the niche firm also gains throughout the assistance mode bilateral-access region.

\Needspace{8\baselineskip}
\emph{(iii) Both firms' gains under delegation mode.}
The one-sided delegation mode gains can be written as
\begin{align}
\frac{\pi_{B,(1,0)}^{d}-\pi_{B0}}{t\eta_0}
&=\frac{s[16-(1-s)\alpha^2]}{18(1-s)\alpha}>0,\\
\frac{\pi_{N,(1,0)}^{d}-\pi_{N0}}{t\eta_0}
&=\frac{s[4-(1-s)\alpha^2]}{18(1-s)\alpha}>0,\\
\frac{\pi_{B,(0,1)}^{d}-\pi_{B0}}{t\eta_0}
&=\frac{s[4-(1-s)(2-\alpha)^2]}{18(1-s)\alpha}>0,\\
\frac{\pi_{N,(0,1)}^{d}-\pi_{N0}}{t\eta_0}
&=\frac{s[16-(1-s)(2-\alpha)^2]}{18(1-s)\alpha}>0.
\label{eq:profit-one-sided-baseline-gains-app}
\end{align}
The signs use $0<\alpha<1$, $0<1-s<1$, and $2-\alpha<2$.

When delegation mode sustains bilateral access, each firm's access constraint gives it at least its excluded-firm profit from the corresponding one-sided profile. Both of those profits strictly exceed their no-LLM benchmarks, so both firms also gain under bilateral delegation mode.
\end{proof}

\begin{proof}[Proof of Theorem~\ref{res:T3}]
Hold $s,\alpha,\eta_0,t,v$ fixed, and recall the bilateral-access thresholds $k_a=\underline\kappa^{a}$ and $k_d=\underline\kappa_B^{d}$. Under assistance mode, we maximize $\Pi^{a}$; under delegation mode, we maximize $\underline\Pi^{d}$, the lower total profit across access equilibria at each accuracy.

\emph{(i) Assistance mode.}
Lemma~\ref{lem:firm-profits-main} implies that total profit strictly increases with accuracy within both bilateral and incumbent-only access. If $1/\sqrt{\eta_0}<k_a$, access is incumbent-only throughout the feasible set, so maximum feasible accuracy uniquely maximizes profit.

Now suppose bilateral access is feasible. Its highest profit occurs at $1/\sqrt{\eta_0}$. Incumbent-only profit increases as accuracy approaches $k_a$ from below, with limit
\begin{equation}
\lim_{\kappa\uparrow k_a}\Pi_{(1,0)}^{a}(\kappa)
=\frac{t\eta_0[9+(1-\alpha)^2]}
{9\alpha(1-s+s/k_a)}.
\label{eq:app-profit-boundary-limit-A}
\end{equation}
We then compare total profit under bilateral access at the maximum feasible accuracy with the incumbent-only profit limit as $\kappa$ approaches
$k_a$ from below. These two values are equal when
\[
\frac{9+(1-s)^2(1-\alpha)^2}{(1-s)\alpha+s\eta_0}
=
\frac{9+(1-\alpha)^2}{\alpha(1-s+s/k_a)}.
\]
Solving this equality for baseline fit accuracy $\eta_0$ gives the cutoff
\begin{equation}\label{eq:app-profit-cutoff-A}
\widehat\eta_{\Pi}^{a}(s,\alpha)
=
\frac{\alpha\left\{
\dfrac{9+(1-s)^2(1-\alpha)^2}{k_a}
-(1-s)(2-s)(1-\alpha)^2
\right\}}
{9+(1-\alpha)^2}.
\end{equation}
To determine which profit is higher on either side of this cutoff, subtract the incumbent-only profit limit from maximum-accuracy bilateral profit:
\begin{align}
&\frac{\Pi_{(1,1)}(1/\sqrt{\eta_0})
-\lim_{\kappa\uparrow k_a}\Pi_{(1,0)}^{a}(\kappa)}
{t\eta_0}=
\frac{s[9+(1-\alpha)^2](\widehat\eta_{\Pi}^{a}-\eta_0)}
{9\alpha(1-s+s/k_a)[(1-s)\alpha+s\eta_0]}.
\label{eq:profit-assistance-frontier-condition-app}
\end{align}
All factors other than $\widehat\eta_{\Pi}^{a}-\eta_0$ are positive.
Thus maximum-accuracy bilateral profit is higher when
$\eta_0<\widehat\eta_{\Pi}^{a}$, the two values are equal at the cutoff, and the incumbent-only profit limit is higher when $\eta_0>\widehat\eta_{\Pi}^{a}$.

The cutoff lies below $1/k_a^2$. To see why, consider
$\eta_0=1/k_a^2$, so that the maximum feasible accuracy is exactly $k_a$. At this access threshold, the niche firm is indifferent between granting and withholding access, whereas its access strictly reduces incumbent profit, as shown in the proof of
Proposition~\ref{res:P4}. Bilateral total profit is therefore below the incumbent-only profit limit. The profit difference above is negative at $\eta_0=1/k_a^2$, implying $\widehat\eta_{\Pi}^{a}<1/k_a^2$.

\emph{(ii) Delegation mode.}
One-sided profits do not depend on agent accuracy. When both one-sided equilibria exist, niche-only access gives the lower total profit, since
\[
\Pi_{(1,0)}^{d}-\Pi_{(0,1)}^{d}
=\frac{4t\eta_0s(1-\alpha)}{9\alpha}>0.
\]
Thus $\underline\Pi^{d}(\kappa)=\Pi_{(0,1)}^{d}$ for every feasible $\kappa<k_d$. If $1/\sqrt{\eta_0}<k_d$, bilateral access is infeasible and every feasible accuracy maximizes this constant lower total profit.

When bilateral access is feasible, total profit strictly increases with accuracy within that profile. We therefore compare bilateral profit at the maximum feasible accuracy with the constant niche-only profit. These values are equal when
\[
\frac{9+(1-s)^2(1-\alpha)^2}{(1-s)\alpha+s\eta_0}
=
\frac{9+[(1-s)(1-\alpha)-s]^2}{(1-s)\alpha}.
\]
Solving for $\eta_0$ yields the baseline-accuracy cutoff
\begin{equation}\label{eq:app-profit-cutoff-D}
\widehat\eta_{\Pi}^{d}(s,\alpha)
=
\frac{(1-s)\alpha[2(1-s)(1-\alpha)-s]}
{9+[(1-s)(1-\alpha)-s]^2}.
\end{equation}
To determine which profit is higher on either side of this cutoff, subtract niche-only profit from maximum-accuracy bilateral profit:
\begin{align}
&\frac{\Pi_{(1,1)}(1/\sqrt{\eta_0})-\Pi_{(0,1)}^{d}}
{t\eta_0}=
\frac{s\left\{9+[(1-s)(1-\alpha)-s]^2\right\}
(\widehat\eta_{\Pi}^{d}-\eta_0)}
{9(1-s)\alpha[(1-s)\alpha+s\eta_0]}.
\label{eq:profit-delegation-frontier-condition-app}
\end{align}
All factors other than $\widehat\eta_{\Pi}^{d}-\eta_0$ are positive.
Thus maximum-accuracy bilateral profit is higher when
$\eta_0<\widehat\eta_{\Pi}^{d}$, the two values are equal at the
cutoff, and niche-only profit is higher when
$\eta_0>\widehat\eta_{\Pi}^{d}$.

The cutoff satisfies $\widehat\eta_{\Pi}^{d}<1/k_d^2$.
To establish this bound, consider profits at $k_d$. By its definition, the incumbent is indifferent between granting access alongside the niche firm and remaining excluded. The niche firm, however, earns strictly more when it alone grants
access. Consequently, $\Pi_{(1,1)}(k_d)<\Pi_{(0,1)}^d$. Now set $\eta_0=1/k_d^2$, so that maximum feasible accuracy is
exactly $k_d$. The profit difference above
is then strictly negative, indicating $\widehat\eta_{\Pi}^{d}<\frac{1}{k_d^2}$.

If bilateral access is infeasible, $\eta_0>1/k_d^2$, every feasible accuracy yields one-sided access and the same lower total profit. Hence,
\[
\operatorname*{arg\,max}_{\kappa\in\mathcal K(\eta_0)}
\underline\Pi^{d}(\kappa)
=[1,1/\sqrt{\eta_0}].
\]

If bilateral access is feasible, $\eta_0\leq1/k_d^2$, then comparing maximum-accuracy bilateral profit with the constant niche-only profit gives
\[
\operatorname*{arg\,max}_{\kappa\in\mathcal K(\eta_0)}
\underline\Pi^{d}(\kappa)
=\begin{cases}
\{1/\sqrt{\eta_0}\},
&\eta_0<\widehat\eta_{\Pi}^{d},\\[2pt]
\{1/\sqrt{\eta_0}\}\cup[1,k_d),
&\eta_0=\widehat\eta_{\Pi}^{d},\\[2pt]
[1,k_d),
&\widehat\eta_{\Pi}^{d}<\eta_0\leq1/k_d^2.
\end{cases}
\]
Below the cutoff, maximum feasible accuracy uniquely maximizes profit. At the cutoff, it ties with every accuracy preserving one-sided access. Above the cutoff, every accuracy below $k_d$ preserves one-sided access and yields strictly more profit than maximum feasible accuracy.
\end{proof}

\end{document}